\PassOptionsToPackage{hyperxmp=false}{doclicense}
\documentclass{sections/ai4sc}

\RenewDocumentCommand{\nonumnote}{m}{}
\RenewDocumentCommand{\logonote}{m}{}

\NewCommandCopy{\acirWriteXmpData}{\xmpdatawrite}
\ExplSyntaxOn
\RenewDocumentCommand \xmpdatawrite { m m }
  {
    \clist_if_in:nnT { Title, Author, Keywords } {#1}
      { \acirWriteXmpData{#1}{#2} }
  }
\ExplSyntaxOff

\makeatletter
\@ifpackageloaded{pdfx}{}{%
  \AddToHook{cmd/maketitle/after}{\hypersetup{pdfsubject={}}}%
}
\makeatother

\usepackage{amsthm}
\usepackage{longtable}
\usepackage{placeins}
\newtheoremstyle{acir}{\topsep}{\topsep}{\itshape}{}{\normalfont}{.}{0.5em}%
    {\textbf{\thmname{#1}\thmnumber{ #2}}\thmnote{ (#3)}}
\theoremstyle{acir}
\newtheorem{theorem}{Theorem}
\newtheorem{proposition}{Proposition}
\newtheorem{assumption}{Assumption}
\newtheorem{corollary}{Corollary}

\begin{document}

\title{Predicting the Unexpected: Importance Surprises in Scholarly Knowledge Graphs}

\author[1]{Seojun Heo}
\fnmark[1]
\ead{huhuh427@sogang.ac.kr}

\author[2]{Doyoung Heo}
\fnmark[1]
\cormark[1]
\ead{dyheo619@kaist.ac.kr}

\address[1]{Department of Mathematics,
Sogang University, Seoul, Republic of Korea}
\address[2]{School of Electrical Engineering,
KAIST, Daejeon, Republic of Korea}

\fntext[1]{These authors contributed equally.}
\cortext[1]{Corresponding author.}

\begin{abstract}
Can we predict which scholarly knowledge items will become more or less important than expected?
In this study, we measure importance based on direct and indirect dependencies in knowledge graphs and define surprise as the relative deviation of future importance growth from historical expectations.
To predict surprise, we propose Age-Conditioned Impulse Regression (ACIR), which incorporates historical utilization, recent changes in dependencies, and the age of knowledge items.
We theoretically derive the fundamental limit of importance prediction in growing knowledge graphs and prove that the proposed family of predictors can approach this limit.
Experiments on scientific citation, mathematical proof, and biological ontology graphs show that ACIR achieves the lowest mean squared error in surprise prediction in 29 out of 36 experimental settings.
ACIR also achieves competitive performance in capturing realized surprise by selecting a limited number of scholarly knowledge items.
\end{abstract}


\ExplSyntaxOn
\box_set_wd:Nn \g_ceur_key_box { 0pt }
\ExplSyntaxOff

\let\acirsavedast\ast
\let\ast\dagger
\let\dagger\acirsavedast
\maketitle
\let\dagger\ast
\let\ast\acirsavedast

\section{Introduction}

\begin{figure}[pos=!htb]
    \centering
    \includegraphics[width=\linewidth]{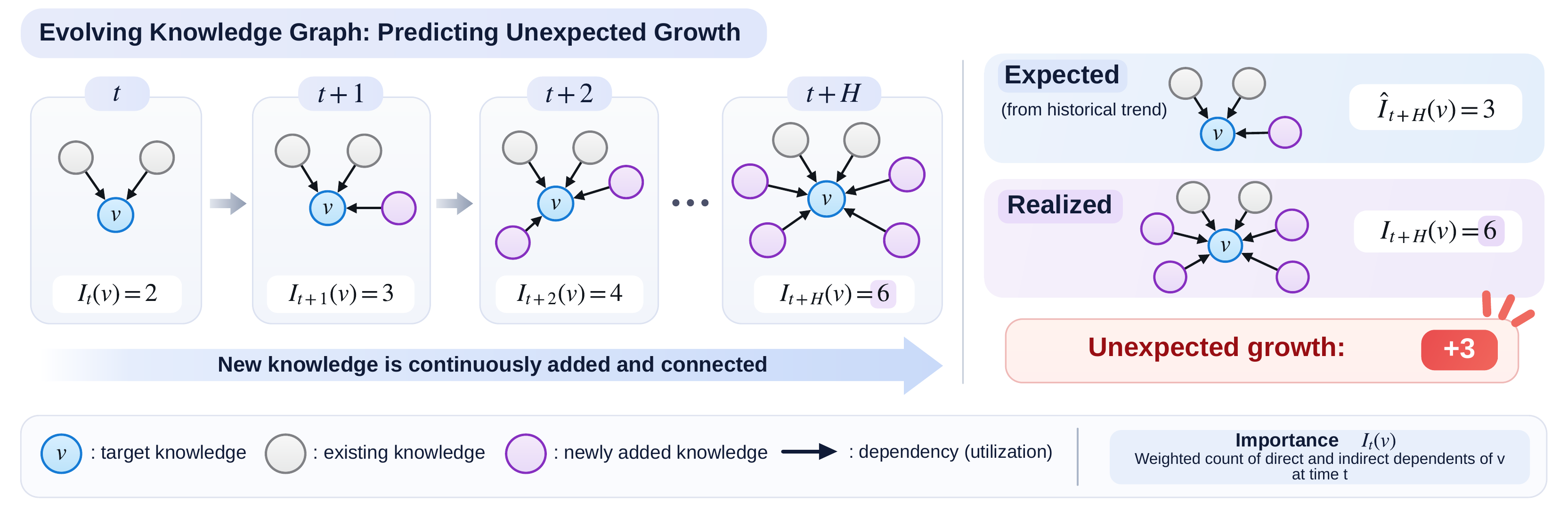}
    \caption{Illustration of unexpected importance growth in an evolving knowledge graph. As new knowledge and dependencies accumulate, existing knowledge may gain substantially more importance than expected from its historical utilization. Our goal is to predict such unexpected changes before they occur. The displayed \(+3\) denotes the difference between realized and historically expected importance growth.}
    \label{fig:knowledge_dynamics}
\end{figure}

The importance of scientific knowledge changes over time. Consider two knowledge items over the same future period. Item A is expected to be used 100 times and is used 500 times. Item B is expected to be used once and is used 100 times. A receives more actual use, while B experiences a much larger relative increase. A widely used item may also receive much less use than expected. We study how to forecast these unexpected changes as new knowledge and dependencies accumulate over time (Figure~\ref{fig:knowledge_dynamics}).

Sudden uptake of overlooked knowledge may indicate its rediscovery or the emergence of new research directions~\cite{ke2015defining,small2014emerging,li2024sleepingbeauties}. Growth below historical expectations may reflect shifting interests or the adoption of alternative methods. Forecasting both kinds of change could help researchers understand how knowledge evolves and identify promising directions.

Previous studies address scientific impact prediction, delayed recognition, and emerging research topics~\cite{wang2013quantifying,jiang2021hints,vanraan2004sleeping,ke2015defining,small2014emerging,li2024sleepingbeauties}. Forecasting the size of upward and downward deviations from an existing item's own historical growth expectation over a fixed horizon remains relatively underexplored.

Our central research question is \textit{Can historical utilization and knowledge dependencies help predict unexpected changes in future knowledge importance?} Knowledge develops through layers of dependencies. A theorem may gain indirect importance as later proofs use a theorem that depends on it~\cite{megill2019metamath,metamathsetmm}. Citation cascades likewise trace indirect links across generations of papers~\cite{min2021cascade}. Forecasting importance therefore requires tracking individual use and surrounding dependencies.

We measure importance through direct and indirect dependencies in evolving knowledge graphs. This measure captures structural utilization, one aspect of scientific value. We define \textit{surprise} as future importance growth relative to a historical reference on the log scale. Age-Conditioned Impulse Regression (ACIR) combines historical utilization, recent dependency changes, and knowledge age to forecast surprise.

For complete historical windows under bounded changes in dependency growth, we derive exact minimax absolute growth errors for two observation models and show that the proposed forecasting family attains the history-aware limit. We also characterize a smallest set of positive impulses sufficient to preserve a positive surprise prediction. Across four evolving knowledge graphs, ACIR achieves the lowest mean squared surprise error in 29 of 36 comparisons.

\section{Related Work}

\noindent\textbf{Scientific Impact Prediction.}
Wang et al.~\cite{wang2013quantifying} studied the dynamics and predictability of long-term scientific impact. Jiang et al.~\cite{jiang2021hints} proposed HINTS, which uses dynamic heterogeneous information networks to predict citation trajectories of new papers, including cold-start cases. Geng et al.~\cite{geng2022dgni} used evolving graph structure and node importance to predict future citations. These studies forecast future impact levels. We forecast relative deviations from historical growth expectations for existing knowledge.

\noindent\textbf{Delayed Recognition and Emerging Knowledge.}
Van Raan~\cite{vanraan2004sleeping} and Ke et al.~\cite{ke2015defining} studied sleeping beauties, publications recognized after a period of limited attention. Li et al.~\cite{li2024sleepingbeauties} used machine learning to identify potential sleeping beauties and breakthrough research early. Eom and Fortunato~\cite{eom2011citation} modeled citation bursts, and Small et al.~\cite{small2014emerging} identified emerging topics through citation networks. We consider existing knowledge of any age or popularity and forecast upward and downward growth deviations over a fixed horizon.

\noindent\textbf{Scientific Surprise and Anomaly Detection.}
Shi and Evans~\cite{shi2023surprising} linked unexpected combinations of scientific contents and contexts to later impact. Dynamic graph anomaly detection examines unusual changes in nodes, edges, and other graph structures~\cite{ekle2024anomaly}. We measure surprise as the deviation of future importance growth from a historical reference and forecast it before observing the new dependencies.

\noindent\textbf{Structural Importance in Evolving Graphs.}
Katz centrality and shortest-path decay centrality measure node importance using indirect connections~\cite{katz1953status,hurajova2018decay}. Min et al.~\cite{min2021cascade} found that citation impact extends across generations of citations. GraphSAGE and Temporal Graph Networks incorporate neighborhood structure and temporal interactions, respectively~\cite{hamilton2017inductive,rossi2020temporal}. We build on these perspectives to forecast importance through direct and indirect dependencies and characterize its prediction limits in growing knowledge graphs.

\section{Problem Formulation}

\subsection{Evolving Knowledge Graph}

Knowledge systems grow as new items and dependencies are recorded. At each positive integer observation time \(t\), let \(V_t\) be the finite set of items observed through \(t\) and \(E_t\subseteq V_t\times V_t\) their recorded dependencies. The snapshot is a directed acyclic graph,
\begin{equation}
    G_t=(V_t,E_t).
    \label{eq:knowledge_graph}
\end{equation}
An edge \((u,v)\in E_t\) means that item \(u\) directly uses or depends on item \(v\). Examples include citations between papers, proof dependencies between theorems, and hierarchical dependencies between ontology concepts.

To measure how long an item has been observed, let \(b(v)\) be its first observation time,
\begin{equation}
    b(v)=\min\{s:v\in V_s\}.
    \label{eq:birth_time}
\end{equation}
An item's age is measured from this observation. Items in the initial snapshot may have existed before the dataset begins.

The graph grows by appending nodes and their dependencies. Existing nodes and edges persist, and each node's outgoing edges are fixed when it first appears. A path starting at an existing node therefore continues to use the same edges among existing nodes, preserving their directed shortest-path distances. The graph history available for prediction at time \(t\) is
\begin{equation}
    \mathcal G_t=(G_1,\ldots,G_t).
    \label{eq:graph_history}
\end{equation}

\subsection{Distance-Discounted Knowledge Importance}

An item can be used directly or through a chain of dependencies. For items \(u,v\in V_t\), let \(d_t(u,v)\) be the number of edges in a shortest directed path from \(u\) to \(v\) in \(G_t\), with \(d_t(u,v)=\infty\) when \(v\) is unreachable. The discount coefficient \(\gamma\in[0,1]\) sets how much weight indirect use receives. The contribution \(g_\gamma(d)\) at positive distance \(d\), including \(d=\infty\), is
\begin{equation}
    g_\gamma(d)=
    \begin{cases}
        1, & d=1,\\
        \gamma^{d-1}, & 2\leq d<\infty,\\
        0, & d=\infty.
    \end{cases}
    \label{eq:distance_discount}
\end{equation}

The cumulative direct utilization \(D_t(v)\) counts items that use \(v\) directly. The cumulative importance \(I_t(v)\) adds indirect use with the distance weights above. With \(\mathbf{1}\{\cdot\}\) denoting the indicator function, these quantities are
\begin{align}
    D_t(v)&=\sum_{u\in V_t}\mathbf{1}\{(u,v)\in E_t\},
    \label{eq:direct_usage}\\
    I_t(v)&=\sum_{u\in V_t\setminus\{v\}}g_\gamma(d_t(u,v)).
    \label{eq:cumulative_importance}
\end{align}
Each item contributes once at its shortest distance. At \(\gamma=0\), \(I_t(v)=D_t(v)\). At \(\gamma=1\), every item that reaches \(v\) contributes one unit.

Let the prediction horizon \(H\) be a positive integer number of future observation steps. The set \(W_t=V_{t+H}\setminus V_t\) contains the items introduced during these steps. For \(v\in V_t\), the forecast target \(Y_t(v)\) measures the increase in importance through the end of the horizon. Since the contributions from existing nodes are preserved, this increase is the sum of contributions from \(W_t\),
\begin{equation}
    Y_t(v)=I_{t+H}(v)-I_t(v)
         =\sum_{w\in W_t}g_\gamma(d_{t+H}(w,v)).
    \label{eq:importance_increment}
\end{equation}
Each new contribution is nonnegative, so \(Y_t(v)\geq 0\).

\subsection{Historical Reference and Surprise}

The same future increase can represent a large departure for an infrequently used item and an ordinary change for an established one. To estimate an item's recent utilization rate, define its direct-use and importance increments at each observation step \(s\) from \(b(v)\) onward,
\begin{equation}
    \Delta D_s(v)=D_s(v)-D_{s-1}(v),\qquad
    \Delta I_s(v)=I_s(v)-I_{s-1}(v).
    \label{eq:usage_increments}
\end{equation}
Cumulative values are zero before \(b(v)\). The first snapshot also pools earlier dependencies, so rate estimation begins with the first observed transition at \(s=2\).

The historical window \(L\) is a positive integer number of steps looking back through \(t\). The horizon \(H\) covers the steps \(t+1\) through \(t+H\) that the model forecasts. At origins with \(t-1\geq L\), the available observations \(\mathcal A_t(v)\) are the steps within the last \(L\) whose ending snapshot contains \(v\),
\begin{equation}
    \mathcal A_t(v)=\{s:\max(2,t-L+1,b(v))\leq s\leq t\}.
    \label{eq:historical_window}
\end{equation}
For a newly observed item, this uses only the part of the window from its first appearance onward. Averaging the importance increments gives the recent rate \(\bar I_t(v)\). Continuing that rate for \(H\) steps gives the reference \(B_t(v)\),
\begin{equation}
    \bar I_t(v)=\frac{1}{|\mathcal A_t(v)|}
        \sum_{s\in\mathcal A_t(v)}\Delta I_s(v),\qquad
    B_t(v)=H\bar I_t(v).
    \label{eq:historical_expectation}
\end{equation}

The signed surprise \(S_t(v)\) measures how much realized growth departs from this reference on a relative scale. We use the natural logarithm throughout and add one unit to keep the score defined at zero growth,
\begin{equation}
    S_t(v)=\log\!\left(\frac{1+Y_t(v)}{1+B_t(v)}\right).
    \label{eq:signed_surprise}
\end{equation}
Positive values indicate growth above the reference. Negative values indicate growth below it.

\subsection{Prediction Objective and Evaluation}

The task is to forecast surprise for every \(v\in V_t\) using observations through \(t\). With model parameters \(\vartheta\) and forecasting function \(F_\vartheta\), the prediction is
\begin{equation}
    \widehat S_t(v)=F_\vartheta(v,\mathcal G_t;\gamma,H,L).
    \label{eq:surprise_predictor}
\end{equation}
The primary metric is the mean squared surprise error \(\operatorname{MSE}_t\) over the candidate nodes at origin \(t\). The learning goal is to minimize its mean over the set \(\mathcal T_{\mathrm{tr}}\) of training origins,
\begin{equation}
    \operatorname{MSE}_t=\frac{1}{|V_t|}\sum_{v\in V_t}
        \bigl(\widehat S_t(v)-S_t(v)\bigr)^2,\qquad
    \min_\vartheta\frac{1}{|\mathcal T_{\mathrm{tr}}|}
        \sum_{t\in\mathcal T_{\mathrm{tr}}}\operatorname{MSE}_t .
    \label{eq:surprise_mse}
\end{equation}
Averaging within each origin gives small and large snapshots the same weight.

As a secondary metric, we measure how much positive surprise a predictor captures when it can select only \(K\) items. Let \(\widehat{\mathcal V}_{t,K}\) contain the \(K\) highest predicted scores and \(\mathcal V_{t,K}^{\star}\) the \(K\) highest actual scores. The evaluator breaks ties by deterministic hash orders specific to the predicted and actual rankings. Only positive realized surprise contributes gain. For any real score \(s\), write \([s]_+=\max(0,s)\). When the maximum obtainable gain is positive, the upward Surprise Capture Ratio is
\begin{equation}
    \operatorname{SCR@K}_t^+
    =\frac{\displaystyle\sum_{v\in\widehat{\mathcal V}_{t,K}}[S_t(v)]_+}
           {\displaystyle\sum_{v\in\mathcal V_{t,K}^{\star}}[S_t(v)]_+}.
    \label{eq:surprise_retrieval}
\end{equation}
We use \(K\in\{25,50,100\}\). Eligible test origins have a complete horizon and at least 100 candidate nodes. We compute MSE and SCR from the same forecasts at each eligible origin and average each metric across origins. For each \(K\), the SCR average uses the origins with positive oracle gain. MSE is the optimization target and the focus of the analysis. SCR measures upward surprise discovery under a fixed retrieval budget.

\section{Methodology}
\label{sec:acir_method}

We forecast future importance from historical utilization and recent changes in use. At time \(t\), the context vector \(h=h_t(v)\in\mathbb{R}^d\) describes item \(v\)'s historical utilization, cumulative importance, age, and graph structure. The impulse vector \(x=x_t(v)\in\mathbb{R}^M\) contains \(M\) components \(x_q\), for \(q=1,\ldots,M\), each measuring a recent deviation from a historical utilization reference.

We define a family of predictors \(\mathcal{F}\) that estimate \(\log(1+Y_t(v))\) as
\begin{equation}
    F(h,x)=F_0(h)+\sum_{q=1}^{M}F_q(h,x_q),
    \qquad F_q(h,0)=0.
    \label{eq:impulse_family}
\end{equation}
Here, \(F_0(h)\) provides a context-based forecast, and \(F_q(h,x_q)\) adjusts the forecast in response to the corresponding impulse. Each response can be nonlinear and depend on the context.

We develop Age-Conditioned Impulse Regression (ACIR) as a specific instance of this family, incorporating historical utilization, recent changes in dependencies, and item age. The following subsections describe its feature construction and learning procedure. Section~\ref{sec:acir_theory} analyzes the theoretical prediction limits of the family \(\mathcal{F}\).

\subsection{Historical Context and Knowledge Impulses}
\label{sec:acir_history}

Items with similar historical averages can have different recent trajectories. To distinguish direct use from the structural use summarized by \(\bar I_t(v)\), compute the mean direct increment \(\bar D_t(v)\) over the same available observations,
\begin{equation}
    \bar D_t(v)=\frac{1}{|\mathcal A_t(v)|}\sum_{s\in\mathcal A_t(v)}\Delta D_s(v).
\end{equation}
The feature calculation uses zero for an empty mean. At eligible origins, the window includes the latest observation for every \(v\in V_t\). To compare use over the forecast horizon on a common log scale, define the importance and direct-use references \(r_t^I(v)\) and \(r_t^D(v)\),
\begin{equation}
    r_t^I(v)=\log(1+H\bar I_t(v))=\log(1+B_t(v)),\qquad
    r_t^D(v)=\log(1+H\bar D_t(v)).
    \label{eq:acir_references}
\end{equation}
The references describe recent levels. The cumulative feature \(\log(1+I_t(v))\) also records use accumulated before the window.

To capture the latest change relative to each reference, scale the most recent increments to \(H\) steps and subtract their references on the log scale. The importance impulse \(x_t^I(v)\) captures direct and indirect use, and the direct-use impulse \(x_t^D(v)\) isolates immediate dependency activity,
\begin{align}
    x_t^I(v)&=\log(1+H\Delta I_t(v))-r_t^I(v),\label{eq:importance_impulse}\\
    x_t^D(v)&=\log(1+H\Delta D_t(v))-r_t^D(v).
\end{align}

\subsection{Neighborhood and Age Conditioning}
\label{sec:acir_neighborhood}

When the items that use \(v\) become more active, their new dependents may also use \(v\) indirectly. Let \(\mathcal N_t^-(v)=\{u\in V_t:(u,v)\in E_t\}\) be the set of items that directly use \(v\). The neighborhood impulse \(x_t^C(v)\) averages their importance impulses so the feature is comparable across neighborhood sizes,
\begin{equation}
    x_t^C(v)=
    \begin{cases}
        \dfrac{\displaystyle\sum_{u\in\mathcal N_t^-(v)}x_t^I(u)}
              {|\mathcal N_t^-(v)|},&\mathcal N_t^-(v)\ne\varnothing,\\[6pt]
        0,&\mathcal N_t^-(v)=\varnothing .
    \end{cases}
    \label{eq:acir_neighborhood_impulse}
\end{equation}
Since \(D_t(v)\) counts incoming neighbors, the indicator \(\mathbf{1}\{D_t(v)>0\}\) distinguishes an empty neighborhood from one with a zero mean impulse.

The same recent change may carry different information for newly observed and established items. Let \(a_t(v)=t-b(v)\) denote observed age. To allow the impulse response to vary with age, use the factor
\begin{equation}
    j_t(v)=\frac{L}{L+a_t(v)}.
    \label{eq:age_factor}
\end{equation}
The existing window \(L\) sets the age scale. The factor is one at first observation, reaches \(1/2\) at age \(L\), and approaches zero as age increases. The context includes both \(\log(1+a_t(v))\) and \(j_t(v)\). Multiplying each impulse by \(j_t(v)\) lets the fitted coefficients determine how its response varies with age.

\subsection{Feature Representation and Learning}
\label{sec:acir_learning}

To describe local dependency structure, use the outgoing degree \(d_t^+(v)=|\{u\in V_t:(v,u)\in E_t\}|\). To record how quickly the graph is growing, let \(n_s=|V_s\setminus V_{s-1}|\) count the nodes first observed at step \(s\geq 2\). The mean count \(\bar n_t\) uses all of the last \(L\) steps, including the latest step and steps with zero arrivals,
\begin{equation}
    \bar n_t=\frac{1}{L}\sum_{s=t-L+1}^t n_s .
\end{equation}

Concatenating the utilization, age and neighborhood, and structure and growth blocks gives the eight-dimensional historical context \(h_t(v)\). Each row below is a column vector within that concatenation.
\begin{equation}
    h_t(v)=
    \begin{bmatrix}
        (r_t^I(v),\,r_t^D(v),\,\log(1+I_t(v)))^\top\\[2pt]
        (\log(1+a_t(v)),\,j_t(v),\,\mathbf{1}\{D_t(v)>0\})^\top\\[2pt]
        (\log(1+d_t^+(v)),\,\log(1+H\bar n_t))^\top
    \end{bmatrix}
    \quad
    \begin{array}{@{}l@{}}
        \text{Utilization level (Section~\ref{sec:acir_history})}\\[2pt]
        \text{Age and neighborhood (Section~\ref{sec:acir_neighborhood})}\\[2pt]
        \text{Structure and growth (Section~\ref{sec:acir_learning})}
    \end{array}
    \label{eq:basic_acir_features}
\end{equation}
Let \(x_t(v)=(x_t^I(v),x_t^D(v),x_t^C(v))^\top\) collect the three impulses. The index \(Q\in\{I,D,C\}\) identifies the importance, direct-use, and neighborhood impulse, respectively. Combining the context, impulses, and age interactions gives the representation
\begin{equation}
    \phi_t(v)=\begin{bmatrix}h_t(v)\\x_t(v)\\j_t(v)x_t(v)\end{bmatrix}
        \in\mathbb{R}^{14}.
    \label{eq:acir_features}
\end{equation}

Let \(\theta_0\in\mathbb{R}\) be the intercept and let \(\eta\in\mathbb{R}^8\) and \(\beta,\xi\in\mathbb{R}^3\) weight the context, impulses, and age interactions, respectively. For impulse \(Q\), the coefficient \(\beta_Q\) weights \(x_t^Q(v)\) and \(\xi_Q\) weights \(j_t(v)x_t^Q(v)\). The raw prediction \(f_t(v)\) estimates the log of one plus future growth,
\begin{equation}
    f_t(v)=\theta_0+\eta^\top h_t(v)+\beta^\top x_t(v)
        +\xi^\top\!\bigl(j_t(v)x_t(v)\bigr).
    \label{eq:acir_raw}
\end{equation}
The score in \eqref{eq:acir_raw} has the form in \eqref{eq:impulse_family}. Its baseline is \(\theta_0+\eta^\top h_t(v)\), and its response to \(x_t^Q(v)\) is \((\beta_Q+j_t(v)\xi_Q)x_t^Q(v)\). The age factor is part of the context in \eqref{eq:basic_acir_features}, and each response vanishes when its impulse is zero.

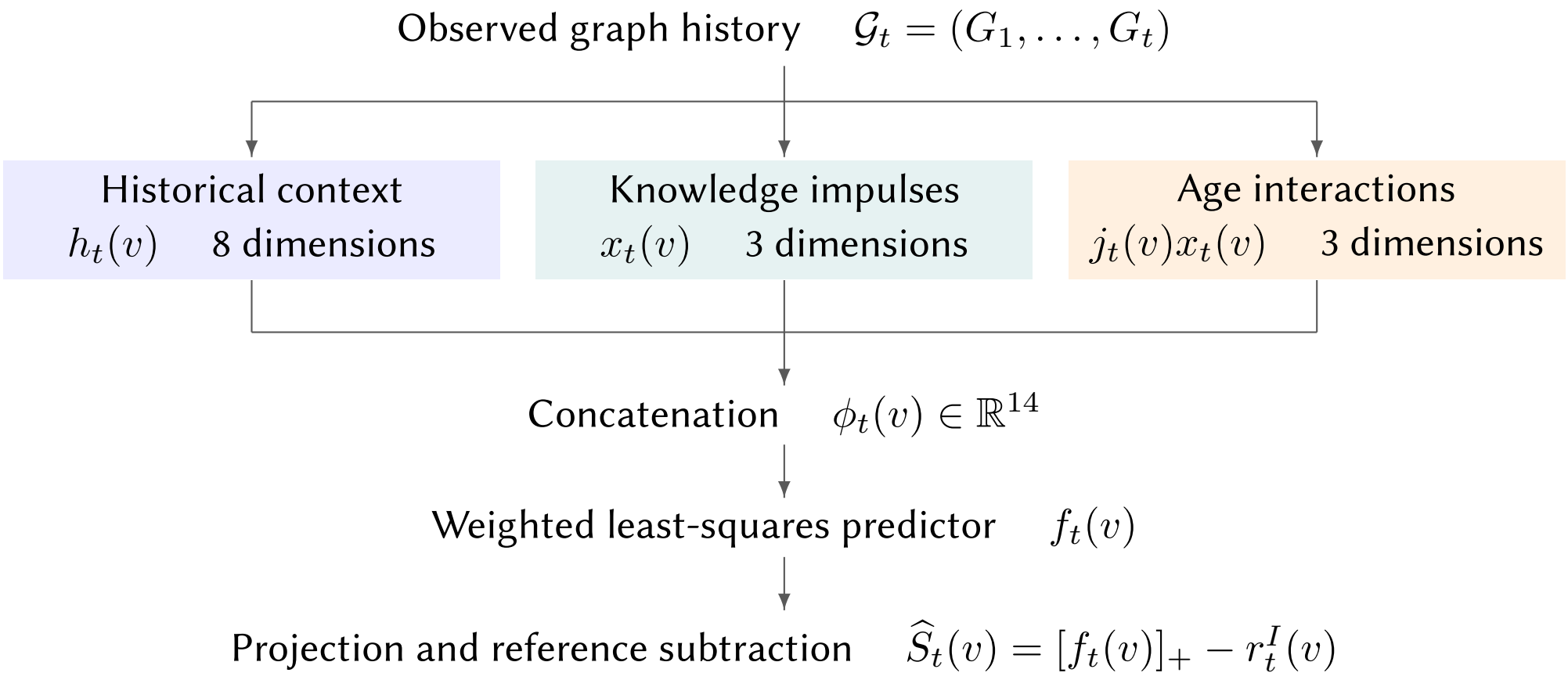
\begin{figure}[!htb]
    \centering
\begingroup
\small
\setlength{\unitlength}{1mm}
\setlength{\fboxsep}{1mm}
\newcommand*{\acirfeature}[3]{%
    \colorbox{#1}{\parbox[c][8mm][c]{40mm}{\centering #2\\[1pt]#3}}%
}
\begin{picture}(132,58)
    \put(66,55){\makebox(0,0){Observed graph history \quad \(\mathcal G_t=(G_1,\ldots,G_t)\)}}
    {\color{black!65}%
        \put(66,52){\line(0,-1){3}}
        \put(21,49){\line(1,0){90}}
        \multiput(21,49)(45,0){3}{\vector(0,-1){4.7}}
        \multiput(21,33.9)(45,0){3}{\line(0,-1){4.4}}
        \put(21,29.5){\line(1,0){90}}
        \put(66,29.5){\vector(0,-1){4.5}}
        \put(66,20){\vector(0,-1){4.5}}
        \put(66,10.5){\vector(0,-1){4.5}}
    }
    \put(21,39){\makebox(0,0){\acirfeature{blue!8}{Historical context}{\(h_t(v)\) \quad 8 dimensions}}}
    \put(66,39){\makebox(0,0){\acirfeature{teal!10}{Knowledge impulses}{\(x_t(v)\) \quad 3 dimensions}}}
    \put(111,39){\makebox(0,0){\acirfeature{orange!12}{Age interactions}{\(j_t(v)x_t(v)\) \quad 3 dimensions}}}
    \put(66,22.5){\makebox(0,0){Concatenation \quad \(\phi_t(v)\in\mathbb{R}^{14}\)}}
    \put(66,13){\makebox(0,0){Weighted least-squares predictor \quad \(f_t(v)\)}}
    \put(66,3){\makebox(0,0){Projection and reference subtraction \quad \(\widehat S_t(v)=[f_t(v)]_+-r_t^I(v)\)}}
\end{picture}
\endgroup
    \caption{Overview of ACIR. Historical context, knowledge impulses, and age interactions form a fourteen-dimensional representation. A single weighted least-squares predictor estimates future importance and its surprise relative to the historical reference.}
    \label{fig:acir}
\end{figure}

For inference (Figure~\ref{fig:acir}), the positive part keeps the predicted growth nonnegative. Subtracting the log-scale reference gives the surprise prediction,
\begin{equation}
    \widehat Y_t(v)=\exp([f_t(v)]_+)-1,\qquad
    \widehat S_t(v)=[f_t(v)]_+-r_t^I(v).
    \label{eq:acir_forecasts}
\end{equation}

The training target is the realized log growth \(z_t(v)=\log(1+Y_t(v))\). The actual surprise is \(S_t(v)=z_t(v)-r_t^I(v)\), so the common reference cancels in the error. Since \(z_t(v)\geq 0\), projection onto the nonnegative scores can only move the raw score closer to the target,
\begin{equation}
    \bigl(\widehat S_t(v)-S_t(v)\bigr)^2
      =\bigl([f_t(v)]_+-z_t(v)\bigr)^2
      \leq\bigl(f_t(v)-z_t(v)\bigr)^2.
    \label{eq:acir_loss_bound}
\end{equation}
ACIR therefore fits all coefficient blocks and the intercept jointly by minimizing an upper bound on the training surprise error in \eqref{eq:surprise_mse}. The least-squares fit uses the raw score and equal weight per origin,
\begin{equation}
    \min_{\theta_0,\eta,\beta,\xi}
    \sum_{t\in\mathcal T_{\mathrm{tr}}}\frac{1}{|V_t|}
    \sum_{v\in V_t}\bigl(f_t(v)-z_t(v)\bigr)^2.
    \label{eq:acir_objective}
\end{equation}

ACIR computes feature means and variances on training rows with those same relative weights. It discards columns that are constant across the training set and centers and scales the remaining columns to unit variance. It then scales each design row, including its intercept and target, by \(1/\sqrt{|V_t|}\) and solves the least-squares system by singular value decomposition. Inference reuses the training transformation. Equations \eqref{eq:acir_raw}--\eqref{eq:acir_forecasts} use original-scale coefficients, obtained by dividing slopes by the training standard deviations and absorbing the centering offsets into the intercept. Removed columns have zero slope. The fixed representation requires at most fifteen coefficients, including the intercept.

\FloatBarrier
\section{Theoretical Analysis}
\label{sec:acir_theory}

In this section, we study the fundamental limits of forecasting future importance in growing knowledge graphs and analyze the theoretical performance and interpretability of the proposed predictor family. We first characterize the minimum achievable worst-case prediction error under different observation models. We then establish that the impulse-aware predictor family can attain the history-aware prediction limit and derive error bounds for individual predictors. Finally, we identify the minimal set of observed factors sufficient to support a positive surprise prediction. All proofs are provided in Appendix~\ref{app:theory_details}.

\subsection{Fundamental Predictability of Growing Knowledge Graphs}
\label{sec:fundamental_predictability}

We compare the prediction limits of aggregated observations and chronological histories. To track new use by distance, for \(s\geq2\), \(v\in V_s\), and integer \(k\geq1\), let \(m_s^{(k)}(v)\) count items first observed at step \(s\) whose shortest directed path to \(v\) has length \(k\).
\begin{equation}
    m_s^{(k)}(v)=\sum_{u\in V_s\setminus V_{s-1}}\mathbf 1\{d_s(u,v)=k\}.
    \label{eq:distance_specific_arrivals}
\end{equation}
Direct use has \(k=1\), and indirect use has \(k\geq2\). Existing items retain their contributions, so weighting new uses by \eqref{eq:distance_discount} gives the importance increment \(\Delta I_s(v)\). Summing over \(H\) steps gives future growth as in~\eqref{eq:importance_increment}.
\begin{equation}
    \Delta I_s(v)=\sum_{k\geq1}g_\gamma(k)m_s^{(k)}(v),
    \qquad
    Y_t(v)=\sum_{j=1}^H\sum_{k\geq1}g_\gamma(k)m_{t+j}^{(k)}(v).
    \label{eq:distance_specific_growth}
\end{equation}
Arbitrarily many new direct uses can follow a fixed history, making the worst-case error unbounded. To obtain finite guarantees, we limit stepwise changes in new use at each distance.

\begin{assumption}[Bounded dependency growth variation]
    \label{ass:dependency_growth_variation}
    For the target \(v\) and each distance \(k\geq1\), let \(\rho_k\geq0\) bound the change in the arrival count between any adjacent steps \(s,s+1\) in the available historical window and prediction horizon combined:
    \begin{equation}
        |m_{s+1}^{(k)}(v)-m_s^{(k)}(v)|\leq\rho_k.
        \label{eq:dependency_growth_variation}
    \end{equation}
    To combine these limits across distances, define the weighted variation bound \(\rho_\gamma=\sum_{k\geq1}g_\gamma(k)\rho_k<\infty\).
\end{assumption}

The change between successive importance increments satisfies \(|\Delta I_{s+1}(v)-\Delta I_s(v)|\leq\rho_\gamma\) by \eqref{eq:importance_step_variation}.

To isolate the value of temporal information, fix \(L,H,\gamma\), the origin \(t\geq L+1\), and the target label \(v\). Let \(\bar m_t^{(k)}(v)\) summarize new use at distance \(k\) by averaging counts over \(\mathcal A_t(v)\) in \eqref{eq:historical_window}. The aggregate observation \(\mathcal O_t^{\mathrm{agg}}(v)\) records the current labeled graph, the target's first observation time, these averages, and the mean number of new nodes \(\bar n_t\) from Section~\ref{sec:acir_learning}. The history-aware observation \(\mathcal O_t^{\mathrm{hist}}(v)\) adds the earlier snapshots in order.
\begin{align}
    \bar m_t^{(k)}(v)&=\frac{1}{|\mathcal A_t(v)|}
        \sum_{s\in\mathcal A_t(v)}m_s^{(k)}(v),\\
    \mathcal O_t^{\mathrm{agg}}(v)&=
        \bigl(G_t,b(v),\{\bar m_t^{(k)}(v)\}_{k\geq1},\bar n_t\bigr),
        \label{eq:aggregate_observation}\\
    \mathcal O_t^{\mathrm{hist}}(v)&=
        \bigl(\mathcal O_t^{\mathrm{agg}}(v),G_{t-L},\ldots,G_{t-1}\bigr).
        \label{eq:history_observation}
\end{align}
The current topology and node identifiers carry no arrival times. The snapshots show when uses occurred and determine the latest increment \(\Delta I_t(v)\).

To compare predictors at fixed bounds \(\{\rho_k\}_{k\geq1}\), let \(\mathfrak G\) contain the append-only graph processes \(\mathcal G\) through \(t+H\) that satisfy Assumption~\ref{ass:dependency_growth_variation} with a complete window \(\mathcal A_t(v)=\{t-L+1,\ldots,t\}\). For either observation \(\mathcal O_t(v)\) in \eqref{eq:aggregate_observation} or \eqref{eq:history_observation}, the minimax error \(\mathcal R^*\) is the smallest achievable worst-case absolute growth error over deterministic predictors \(P\) of \(Y_t(v)\),
\begin{equation}
    \mathcal R^*=\inf_P\sup_{\mathcal G\in\mathfrak G}
        |P(\mathcal O_t(v))-Y_t(v)|,
    \label{eq:observation_minimax}
\end{equation}
Write \(\mathcal R_{\mathrm{agg}}^*\) and \(\mathcal R_{\mathrm{hist}}^*\) for the minimax errors with aggregate and history-aware observations, respectively.

\begin{theorem}[Minimax predictability of knowledge growth]
    \label{thm:minimax_predictability}
    Suppose the \(\rho_k\) are nonnegative integers and only finitely many are nonzero. Under Assumption~\ref{ass:dependency_growth_variation}, with a complete historical window and no additional upper bound on arrivals per step,
    \begin{equation}
        \mathcal R_{\mathrm{agg}}^*(L,H)=\frac{\rho_\gamma H(L+H)}{2},
        \qquad
        \mathcal R_{\mathrm{hist}}^*(L,H)=\frac{\rho_\gamma H(H+1)}{2}.
        \label{eq:observation_minimax_errors}
    \end{equation}
    The difference is
    \begin{equation}
        \mathcal R_{\mathrm{agg}}^*-\mathcal R_{\mathrm{hist}}^*
        =\frac{\rho_\gamma H(L-1)}{2}.
        \label{eq:aggregation_gap}
    \end{equation}
\end{theorem}

With \(L>1\), histories with the same current graph and average utilization can end at different utilization rates. Historical averages hide this difference, leading to the additional worst-case error in \eqref{eq:aggregation_gap}. Chronological snapshots recover the latest rate and remove this additional error. When \(\rho_\gamma>0\), the worst-case error increases with the prediction horizon under both observation models.

\subsection{Optimality of Impulse-Aware Forecasting}
\label{sec:impulse_optimality}

We compare the predictor family \(\mathcal F\) in \eqref{eq:impulse_family} with the history-aware limit from Section~\ref{sec:fundamental_predictability} and bound the error of individual predictors. The history-aware observation in \eqref{eq:history_observation} must determine every component of the context \(h_t(v)\) and the impulses \(x_t(v)\). The context must contain the log historical reference \(r_t^I(v)=\log(1+B_t(v))\) from \eqref{eq:acir_references}, and the impulse vector must contain the importance impulse \(x_t^I(v)\) from \eqref{eq:importance_impulse}.

For \(F\in\mathcal F\), the positive part keeps the predicted growth \(\widehat Y_t^F(v)\) nonnegative. Subtracting the log historical reference from the projected score gives the surprise forecast \(\widehat S_t^F(v)\), as in \eqref{eq:acir_forecasts}.
\begin{equation}
    \widehat Y_t^F(v)=\exp\bigl([F(h_t(v),x_t(v))]_+\bigr)-1,\qquad
    \widehat S_t^F(v)=[F(h_t(v),x_t(v))]_+-r_t^I(v).
    \label{eq:impulse_family_forecasts}
\end{equation}
To compare this family with the observation limits, use the same graph class and absolute growth loss as in \eqref{eq:observation_minimax}. The minimax error \(\mathcal R_{\mathcal F}^*\) is the smallest achievable worst-case error within \(\mathcal F\),
\begin{equation}
    \mathcal R_{\mathcal F}^*
    =\inf_{F\in\mathcal F}\sup_{\mathcal G\in\mathfrak G}
        |\widehat Y_t^F(v)-Y_t(v)|.
    \label{eq:impulse_family_minimax}
\end{equation}

\begin{theorem}[Minimax optimality of impulse-aware predictors]
    \label{thm:impulse_minimax}
    Under the conditions of Theorem~\ref{thm:minimax_predictability},
    \begin{equation}
        \mathcal R_{\mathcal F}^*=\mathcal R_{\mathrm{hist}}^*
        =\frac{\rho_\gamma H(H+1)}{2}.
        \label{eq:impulse_minimax_error}
    \end{equation}
    If \(\rho_\gamma>0\), then
    \begin{equation}
        \frac{\mathcal R_{\mathcal F}^*}{\mathcal R_{\mathrm{agg}}^*}
        =\frac{H+1}{L+H}.
        \label{eq:impulse_minimax_ratio}
    \end{equation}
    Thus \(\mathcal R_{\mathcal F}^*<\mathcal R_{\mathrm{agg}}^*\) when \(\rho_\gamma>0\) and \(L>1\).
\end{theorem}

Theorem~\ref{thm:impulse_minimax} shows that two features suffice to match the worst-case error with full chronological history. The reference and importance impulse together recover the latest importance increment. The score \(F(h_t(v),x_t(v))=r_t^I(v)+x_t^I(v)\) extends that increment across the horizon, yielding \(\widehat Y_t^F(v)=H\Delta I_t(v)\) and attaining the limit in \eqref{eq:impulse_minimax_error}.

For a fixed \(F\in\mathcal F\), the deviation \(\epsilon_t(v)\) measures how far its growth forecast departs from the minimax-optimal latest-rate forecast,
\begin{equation}
    \epsilon_t(v)=|\widehat Y_t^F(v)-H\Delta I_t(v)|.
    \label{eq:latest_rate_deviation}
\end{equation}
Both forecasts are available at \(t\).

\begin{corollary}[Finite-horizon prediction guarantee]
    \label{cor:finite_horizon}
    Under the conditions of Theorem~\ref{thm:impulse_minimax}, every fixed \(F\in\mathcal F\) satisfies
    \begin{align}
        |\widehat Y_t^F(v)-Y_t(v)|&\leq\mathcal R_{\mathcal F}^*+\epsilon_t(v),
            \label{eq:finite_horizon_growth}\\
        |\widehat S_t^F(v)-S_t(v)|&\leq
            \log\!\left(1+\mathcal R_{\mathcal F}^*+\epsilon_t(v)\right).
            \label{eq:finite_horizon_surprise}
    \end{align}
    If
    \begin{equation}
        \sup_{\mathcal G\in\mathfrak G}\epsilon_t(v)
        <\frac{\rho_\gamma H(L-1)}{2},
        \label{eq:uniform_deviation}
    \end{equation}
    then its worst-case absolute growth error is strictly smaller than \(\mathcal R_{\mathrm{agg}}^*\).
\end{corollary}

Corollary~\ref{cor:finite_horizon} bounds absolute growth error by the minimax limit plus the deviation from the latest-rate forecast. Equation~\eqref{eq:finite_horizon_surprise} bounds the corresponding log-scale surprise error. Further context and impulses may improve forecasts for individual items. Adjustments within \eqref{eq:uniform_deviation} preserve the worst-case advantage over aggregation-based forecasting.

The pointwise bounds apply to ACIR because its features are recoverable from history, as shown in Appendix~\ref{app:impulse_minimax}. ACIR uses unconstrained least squares, so applying the corollary's strict worst-case guarantee requires checking \eqref{eq:uniform_deviation} separately.

\subsection{Explaining Knowledge Importance Surprises}
\label{sec:surprise_explanations}

We use the additive structure of the predictor family to identify the observed factors that support a prediction of unexpectedly high future importance. In particular, we seek the smallest set of positive impulses sufficient to preserve a positive surprise prediction.

Omitting the time and item indices, write \(r^I\) for the log reference and \(\widehat S\) for the projected surprise in \eqref{eq:impulse_family_forecasts}. To separate the contributions, let \(c_0\) be the unprojected score with all impulses set to zero and \(c_q\) the change from adding impulse \(q\) at fixed context.
\begin{equation}
    c_0=F_0(h)-r^I,\qquad c_q=F_q(h,x_q)\quad(q=1,\ldots,M).
    \label{eq:surprise_contributions}
\end{equation}
Substituting \eqref{eq:impulse_family} and \eqref{eq:surprise_contributions} into \eqref{eq:impulse_family_forecasts} gives
\begin{equation}
    \widehat S=[F(h,x)]_+-r^I
    =\max\left\{-r^I,\ c_0+\sum_{q=1}^M c_q\right\}.
    \label{eq:projected_surprise_decomposition}
\end{equation}
By \eqref{eq:projected_surprise_decomposition} and \(r^I\geq0\), \(\widehat S>0\) exactly when \(c_0+\sum_{q=1}^M c_q>0\).

For an item with \(\widehat S>0\), keep the context and negative contributions fixed to see which positive impulses are needed in their presence. The retained score is \(c_{\mathrm{base}}=c_0+\sum_{q:c_q<0}c_q\). Let \(p\) count the positive contributions. When \(p>0\), order these contributions as \(c_{(1)}\geq\cdots\geq c_{(p)}>0\).

\begin{proposition}[Minimal explanation of predicted surprises]
    \label{prop:minimal_explanation}
    Suppose \(\widehat S>0\). With any omitted positive impulse inputs set to zero, the minimum number \(k^*\) needed to keep the prediction positive is
    \begin{equation}
        k^*=\min\left\{k\in\{0,\ldots,p\}:
            c_{\mathrm{base}}+\sum_{i=1}^{k}c_{(i)}>0\right\},
        \label{eq:minimal_explanation}
    \end{equation}
    with the empty sum equal to zero. The \(k^*\) largest positive contributions give one sufficient subset of minimum size.
\end{proposition}

When \(k^*=0\), the retained context and negative contributions are sufficient to preserve a positive prediction. When \(k^*=1\), a single positive contribution suffices under those conditions. Larger values of \(k^*\) indicate that several positive contributions are needed together.

In ACIR, these contributions correspond to changes in direct utilization, overall importance including indirect use, and activity among the items that directly use the target. The fitted response determines whether each observed change raises the forecast. The minimal set points to the evidence behind the prediction and may help identify knowledge items or dependencies that warrant further study.

These explanations describe the fitted model's predictions. Setting impulses to zero may create feature combinations that do not occur in actual graphs, and several sets of impulses may have the same minimum size. Establishing causal relationships requires additional evidence.

\section{Experiments}
\label{sec:experiments}

We evaluate ACIR on four evolving knowledge graphs. We report surprise MSE and upward SCR across historical windows, prediction horizons, and distance discounts, and discuss how performance varies with observed utilization patterns.

\subsection{Experimental Setup}
\label{sec:experimental_setup}

Table~\ref{tab:dataset_statistics} summarizes the monthly graphs. HepTh~\cite{snaphepth} and HepPh~\cite{snaphepph} are chronological pilot subsets of the SNAP citation networks described by Leskovec et al.~\cite{leskovec2005graphs}. The Metamath graph records proof dependencies extracted from monthly revisions of the \texttt{set.mm} theorem database~\cite{metamathmonthly2020}. The Gene Ontology (GO) graph uses explicit \texttt{is\_a} dependencies from official monthly releases~\cite{goarchive2018,ashburner2000geneontology,goc2026knowledgebase}. In GO, importance measures the growth of a term's dependent substructure. We fix outgoing dependencies at first observation. Appendix~\ref{app:dataset_construction} details the graph construction.

\begin{table}[!htbp]
    \centering
    \caption{Constructed monthly graphs. The citation dates are accession months decoded for the pilot subsets.}
    \label{tab:dataset_statistics}
    \small
    \begin{tabular}{@{}llrrrl@{}}
        \toprule
        Dataset & Observation period & Months & Nodes & Edges & Dependency\\
        \midrule
        HepTh    & 1992-01 to 1995-01 & 37 & 5,057  & 13,391  & Citation\\
        HepPh    & 1992-03 to 1995-03 & 37 & 5,114  & 15,054  & Citation\\
        Metamath & 2015-05 to 2020-04 & 60 & 15,902 & 252,690 & Proof dependency\\
        GO       & 2014-01 to 2018-12 & 60 & 46,058 & 76,473  & Explicit \texttt{is\_a}\\
        \bottomrule
    \end{tabular}
\end{table}

Latest Rate (LR) projects the latest importance increment over \(H\) steps, producing the surprise forecast \(x_t^I(v)\). This parameter-free rule attains the minimax absolute growth error under the conditions of Theorem~\ref{thm:impulse_minimax}.

Historical Mean (HM) uses the recent average increment, and Linear Trend (LT) extrapolates a fitted trend~\cite{hyndman2021forecasting}. Preferential Attachment (PA) allocates predicted growth by smoothed in-degree~\cite{price1976cumulative}. PageRank (PR) allocates it by the node's PageRank score~\cite{brin1998anatomy}. GraphSAGE aggregates neighborhood features~\cite{hamilton2017inductive}. The Temporal Graph Network (TGN) maintains a memory of timed interactions~\cite{rossi2020temporal}. All eight methods share candidates, prediction origins, and targets within each setting. Model fitting uses chronological training partitions, and neural checkpoint selection uses validation origins. We score the same forecasts using surprise MSE and upward SCR at \(K\in\{25,50,100\}\), then average over eligible test origins as in \eqref{eq:surprise_mse} and \eqref{eq:surprise_retrieval}.

The default is \((L,H,\gamma)=(6,3,0.5)\), where \(L\) and \(H\) are in months. We vary one parameter at a time across nine distinct settings per dataset. Appendix~\ref{app:experimental_protocol} gives the protocol.

\subsection{Results and Discussion}
\label{sec:forecasting_performance}

Across four datasets and nine settings, ACIR has the lowest mean MSE in 29 of 36 comparisons and ranks among the top two in 35. It leads on MSE in every setting on both citation graphs and has lower mean MSE than LR in all 36 settings. ACIR has the highest mean upward SCR in 40 of 108 comparisons. LR leads mean SCR at \(K=25\) and \(50\) on HepPh at \(L=12\). It also exceeds ACIR at \(K=100\) on Metamath at \(H=1\), where Linear Trend leads.

ACIR maintains competitive mean MSE across the historical windows in Figure~\ref{fig:sweep_L}. On Metamath it leads all four metrics at \(L=3\), while TGN has lower mean MSE at the two longer windows.

\begingroup
\setlength{\textfloatsep}{8pt plus 2pt minus 2pt}

\begin{figure}[pos=!t]
    \centering
    \includegraphics[width=\linewidth]{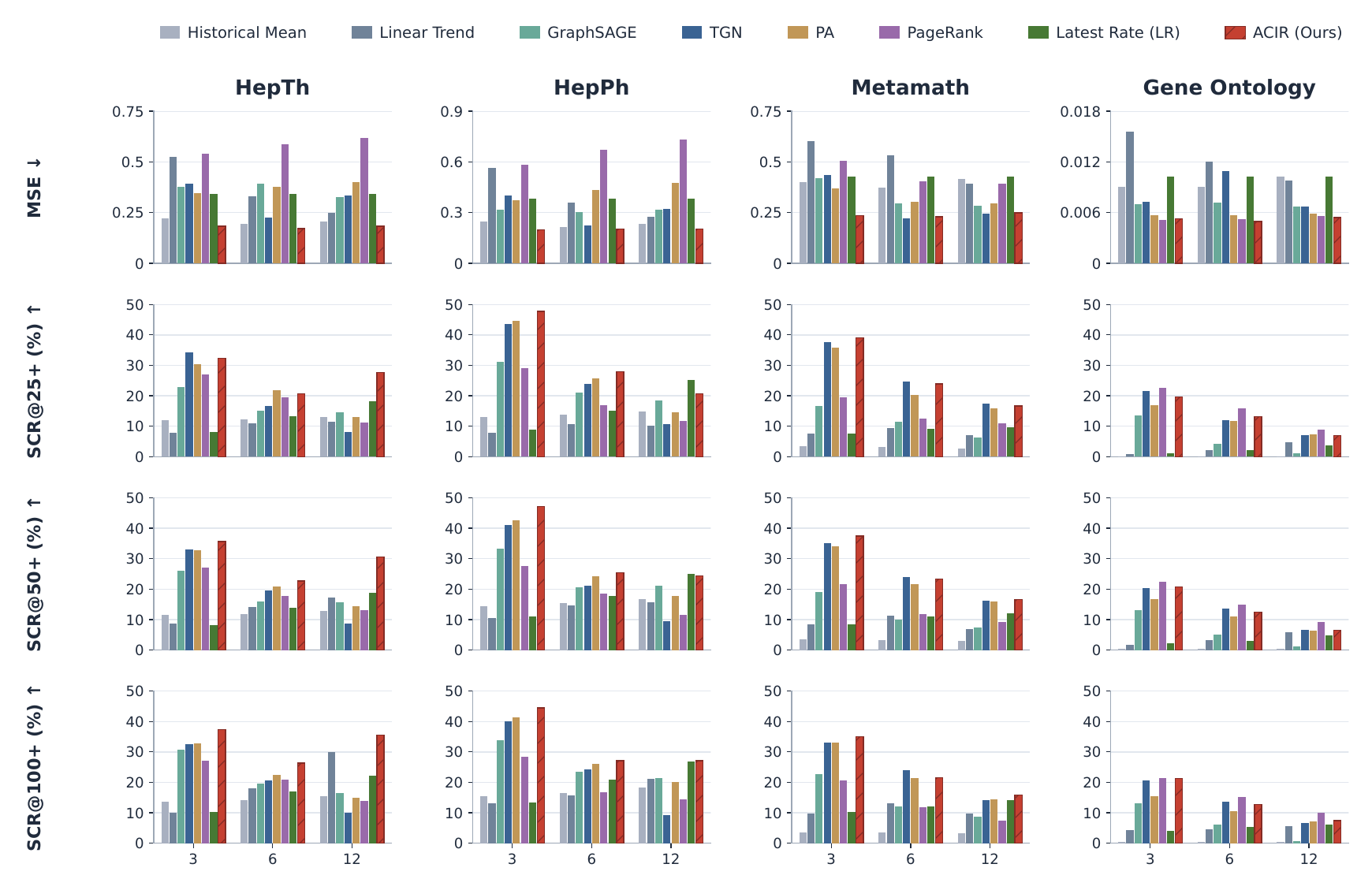}
    \caption{Historical window \(L\in\{3,6,12\}\) months, with \(H=3\) months and \(\gamma=0.5\). Bars show means across eligible test origins. MSE scales vary by dataset. SCR is shown as a percentage.}
    \label{fig:sweep_L}
\end{figure}

\FloatBarrier

\begin{figure}[pos=!t]
    \centering
    \includegraphics[width=\linewidth]{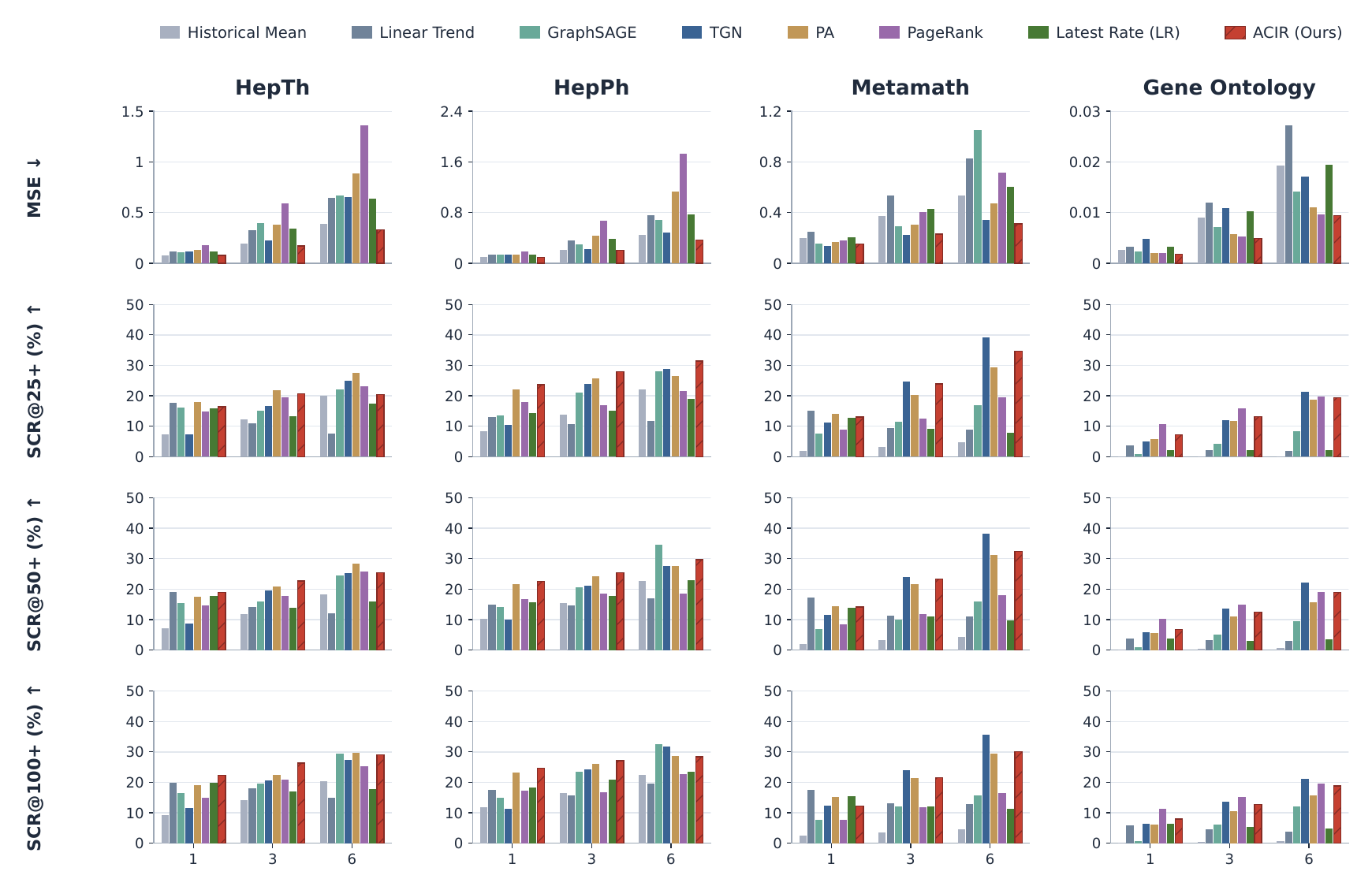}
    \caption{Forecast horizon \(H\in\{1,3,6\}\) months, with \(L=6\) months and \(\gamma=0.5\). Bars show means across eligible test origins. MSE scales vary by dataset. SCR is shown as a percentage.}
    \label{fig:sweep_H}
\end{figure}

\FloatBarrier

ACIR has the lowest mean MSE on all four graphs at the six-month horizon in Figure~\ref{fig:sweep_H}. Each six-month citation experiment contains only three test origins, so these results describe a short test window for the citation graphs.

Figure~\ref{fig:sweep_gamma} varies the weight of indirect use in \eqref{eq:distance_discount}. Each discount changes the growth target and its historical reference, so we compare methods at the same \(\gamma\).

\begin{figure}[pos=t]
    \centering
    \includegraphics[width=\linewidth]{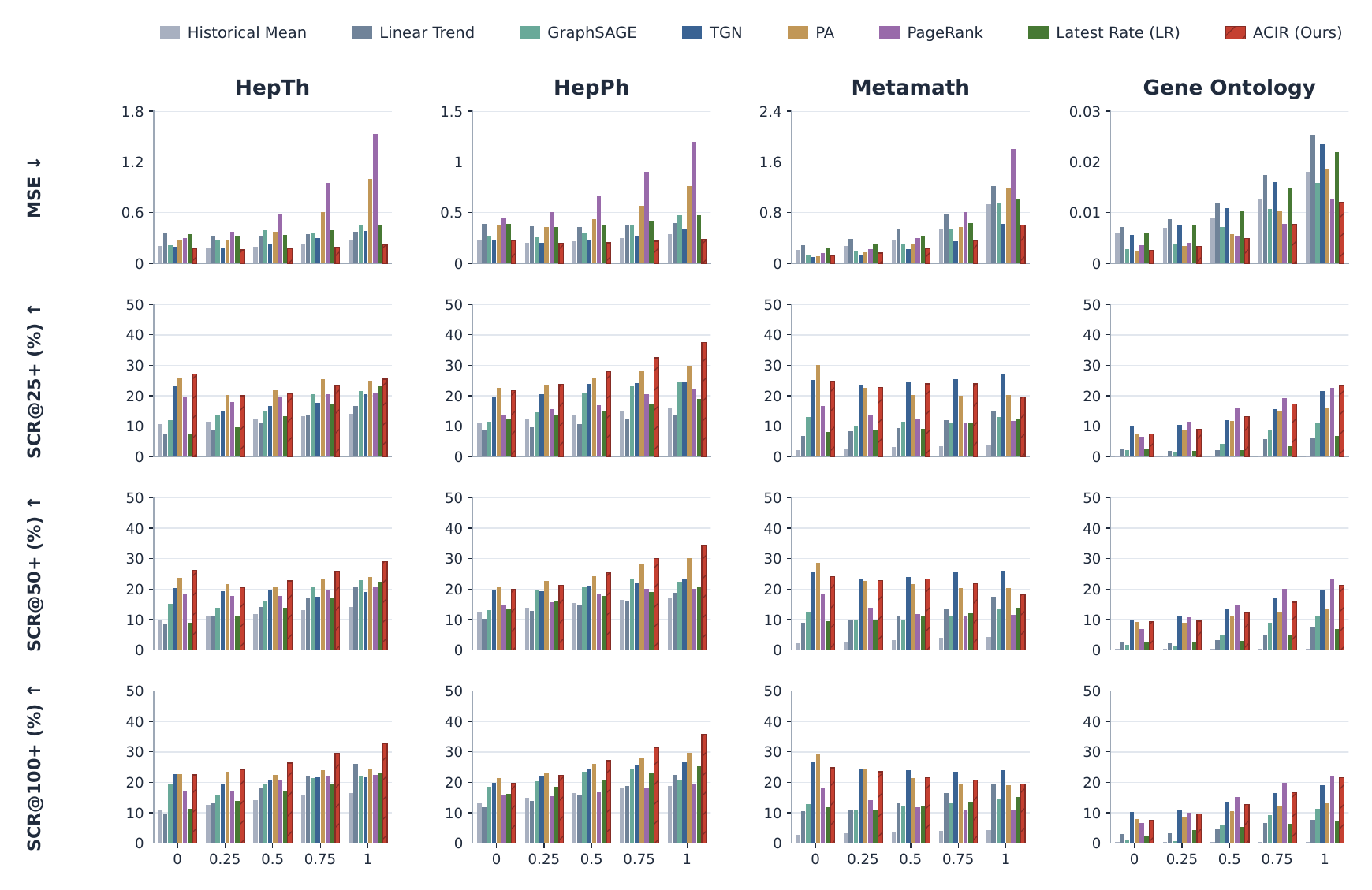}
    \caption{Distance discount \(\gamma\in\{0,0.25,0.5,0.75,1\}\), with \(L=6\) months and \(H=3\) months. Bars show means across eligible test origins. MSE scales vary by dataset. SCR is shown as a percentage.}
    \label{fig:sweep_gamma}
\end{figure}

On Metamath, TGN has the lowest mean MSE at smaller \(\gamma\) values and ACIR at the two largest. On GO, ACIR has the lowest mean MSE at every positive value tested. At \(\gamma=1\), ACIR leads on mean MSE across all four graphs and on mean upward SCR at all three budgets on both citation graphs. At this discount, TGN leads SCR at all three budgets on Metamath, and PageRank leads at the two larger budgets on GO. Appendix~\ref{app:complete_results} reports the full results.

Smaller \(\gamma\) values place greater relative weight on direct utilization. In Metamath, previously active theorems can stop receiving use abruptly. TGN's retained interaction history may help anticipate these changes. Its MSE rises when that memory is reset at the default setting (Appendix~\ref{app:failure_analysis}). As \(\gamma\) increases, indirect dependencies contribute more to importance growth. ACIR's overall importance impulse and changes in use among neighboring items may help explain its lower MSE at larger \(\gamma\).

On GO, only about \(1.1\%\) of candidates grow at an average test origin, and most terms in the actual top 100 by surprise have no recent growth (Appendix~\ref{app:failure_analysis}). These terms provide little recent activity for history and impulse features to draw on. The difference between ACIR's lower default MSE and PageRank's higher SCR illustrates how average prediction error and the discovery of large positive surprises can favor different methods.

ACIR is competitive across the evaluated graphs, particularly on citation networks, at longer horizons, and when indirect use receives substantial weight. The results suggest that combining historical utilization, recent changes, and dependency structure is useful for forecasting importance. Abrupt losses of use and growth after inactivity remain challenging, and accurate forecasts on average can still miss extreme positive surprises.
\FloatBarrier
\endgroup

\section{Discussion}
\label{sec:discussion}

In this study, we investigated whether unexpected changes in knowledge importance can be predicted from historical utilization and dependency relationships. We defined knowledge importance through direct and indirect dependencies and introduced surprise as a measure of deviation from historical expectations. We theoretically characterized the limits of importance prediction under bounded changes in dependency growth. Through experiments on four knowledge graphs, we showed that ACIR achieves competitive prediction performance with a simple structure. These results suggest that the evolution of dependency relationships provides useful information for understanding and predicting future knowledge importance.

This study has several limitations. Our definition of importance focuses on structural utilization, which captures only part of the scientific value of knowledge. In particular, we did not extensively investigate the semantic content of knowledge or the semantic relationships between knowledge items. Our formulation also assumes that knowledge and its dependencies accumulate over time, although existing knowledge can be revised, replaced, or removed. Furthermore, predicting large surprises remains challenging, especially for knowledge with limited historical utilization.

Future research could improve prediction by combining structural information with semantic embeddings of knowledge items. Such information may help identify potential relationships between knowledge items before explicit dependencies appear. Another promising direction is to extend prediction toward reasoning about knowledge evolution. Proposition~\ref{prop:minimal_explanation} provides a mathematical basis for identifying the factors that support a predicted positive surprise. Building on this result, future studies could investigate why certain knowledge is expected to become important and how changes in knowledge relationships may affect its future importance. These developments could support AI-assisted scientific discovery by identifying overlooked knowledge, suggesting new connections between existing ideas, and exploring promising research directions.

\section*{Declaration on Generative AI}
During the preparation of this work, the authors used ChatGPT for abstract drafting, text translation, and language refinement, and OpenAI Codex for text organization, citation management, and formatting assistance. The authors reviewed and edited the resulting content and assume full responsibility for the manuscript.

\section*{Acknowledgement}
We would like to express our deepest gratitude to our parents, Tae-won Heo and Seung-hee Min, for their constant love and unwavering encouragement and support, which made this paper possible.

We are grateful to Presbyter Jeong-rye Park, who, during one of our visits, showed us photographs of her two grandchildren who had earned doctoral and master’s degrees, respectively, at Korea’s most prestigious universities. She told us that if we held fast to the Lord, we too would grow in the same way. We thank the Lord Jesus for guiding us to grow just as she had said. We hope that the knowledge we gain, the fruits of our research, and all our experiences in life may serve as salt and light in this world, even in a small way.

\bibliography{sections/ai4sc/references,sections/ai4sc/experiments/experiment_references}

\clearpage
\pdfbookmark[1]{Appendix Index}{appendix-index}
\section*{Appendix Index}

\begingroup
\setlength{\parskip}{0.45\baselineskip}
\newcommand{\appendixindexentry}[2]{%
    \noindent\hyperref[#1]{\makebox[2.7em][l]{\ref*{#1}}#2}%
    \nobreak\dotfill\nobreak\enspace\pageref{#1}\par
}

{\bfseries\appendixindexentry{app:theory_details}{\nameref*{app:theory_details}}}
{\setlength{\leftskip}{1.25em}
\appendixindexentry{app:minimax_predictability}{Proof of Theorem~\ref*{thm:minimax_predictability}}
\appendixindexentry{app:impulse_minimax}{Proof of Theorem~\ref*{thm:impulse_minimax}}
\appendixindexentry{app:finite_horizon}{Proof of Corollary~\ref*{cor:finite_horizon}}
\appendixindexentry{app:minimal_explanation}{Proof of Proposition~\ref*{prop:minimal_explanation}}
}

\medskip
{\bfseries\appendixindexentry{app:additional_experiments}{\nameref*{app:additional_experiments}}}
{\setlength{\leftskip}{1.25em}
\appendixindexentry{app:dataset_construction}{\nameref*{app:dataset_construction}}
\appendixindexentry{app:experimental_protocol}{\nameref*{app:experimental_protocol}}
\appendixindexentry{app:gamma_sweep}{\nameref*{app:gamma_sweep}}
\appendixindexentry{app:complete_results}{\nameref*{app:complete_results}}
\appendixindexentry{app:failure_analysis}{\nameref*{app:failure_analysis}}
}
\endgroup

\clearpage

\appendix
\section{Theoretical Details and Proofs}
\label{app:theory_details}

\subsection{Proof of Theorem~\ref{thm:minimax_predictability}}
\label{app:minimax_predictability}

\subsubsection{Upper Bounds}

Use the increment formula \eqref{eq:distance_specific_growth}, the count bound \eqref{eq:dependency_growth_variation}, and the nonnegative distance weights.
\begin{equation}
    \begin{aligned}
    |\Delta I_{s+1}(v)-\Delta I_s(v)|
    &=\left|\sum_{k\geq1}g_\gamma(k)\bigl(m_{s+1}^{(k)}(v)-m_s^{(k)}(v)\bigr)\right|\\
    &\leq\sum_{k\geq1}g_\gamma(k)|m_{s+1}^{(k)}(v)-m_s^{(k)}(v)|\\
    &\leq\sum_{k\geq1}g_\gamma(k)\rho_k=\rho_\gamma.
    \end{aligned}
    \label{eq:importance_step_variation}
\end{equation}

For steps \(a\leq b\) in the historical window and prediction horizon, write the difference between their importance increments as a sum of adjacent changes. By \eqref{eq:importance_step_variation},
\[
    \begin{aligned}
    |\Delta I_b(v)-\Delta I_a(v)|
    &=\left|\sum_{s=a}^{b-1}\bigl(\Delta I_{s+1}(v)-\Delta I_s(v)\bigr)\right|\\
    &\leq\sum_{s=a}^{b-1}|\Delta I_{s+1}(v)-\Delta I_s(v)|\\
    &\leq (b-a)\rho_\gamma.
    \end{aligned}
\]
The complete window in \eqref{eq:historical_expectation} contains steps \(t,t-1,\ldots,t-L+1\). Averaging their deviations from the latest increment gives
\begin{equation}
    \begin{aligned}
    |\Delta I_t(v)-\bar I_t(v)|
    &=\left|\frac{1}{L}\sum_{i=0}^{L-1}\bigl(\Delta I_t(v)-\Delta I_{t-i}(v)\bigr)\right|\\
    &\leq\frac{1}{L}\sum_{i=0}^{L-1}|\Delta I_t(v)-\Delta I_{t-i}(v)|\\
    &\leq\frac{\rho_\gamma}{L}\sum_{i=0}^{L-1}i
      =\frac{\rho_\gamma(L-1)}{2}.
    \end{aligned}
    \label{eq:latest_rate_vs_average}
\end{equation}
Within the horizon, \(Y_t(v)=\sum_{i=1}^H\Delta I_{t+i}(v)\) by \eqref{eq:usage_increments} and \eqref{eq:importance_increment}. Comparing each future increment with the latest one yields
\begin{equation}
    \begin{aligned}
    |Y_t(v)-H\Delta I_t(v)|
    &=\left|\sum_{i=1}^H\bigl(\Delta I_{t+i}(v)-\Delta I_t(v)\bigr)\right|\\
    &\leq\sum_{i=1}^H|\Delta I_{t+i}(v)-\Delta I_t(v)|\\
    &\leq\rho_\gamma\sum_{i=1}^H i
      =\frac{\rho_\gamma H(H+1)}{2}.
    \end{aligned}
    \label{eq:latest_rate_upper_bound}
\end{equation}
The history-aware predictor computes \(H\Delta I_t(v)\) from \(G_{t-1}\) and \(G_t\), so \eqref{eq:latest_rate_upper_bound} gives an upper bound on \(\mathcal R_{\mathrm{hist}}^*\).

The aggregation-based predictor computes \(B_t(v)\) from the distance-specific averages in \eqref{eq:aggregate_observation}. Using \eqref{eq:historical_expectation} and \eqref{eq:distance_specific_growth},
\[
    \begin{aligned}
    B_t(v)&=\frac{H}{L}\sum_{s=t-L+1}^{t}\Delta I_s(v)\\
    &=H\sum_{k\geq1}g_\gamma(k)
       \left(\frac{1}{L}\sum_{s=t-L+1}^{t}m_s^{(k)}(v)\right)\\
    &=H\sum_{k\geq1}g_\gamma(k)\bar m_t^{(k)}(v).
    \end{aligned}
\]
Since \(B_t(v)=H\bar I_t(v)\), the error of this predictor satisfies
\[
    \begin{aligned}
    |Y_t(v)-B_t(v)|
    &\leq |Y_t(v)-H\Delta I_t(v)|+H|\Delta I_t(v)-\bar I_t(v)|\\
    &\leq \frac{\rho_\gamma H(H+1)}{2}+\frac{\rho_\gamma H(L-1)}{2}\\
    &=\frac{\rho_\gamma H(L+H)}{2}.
    \end{aligned}
\]
The second line uses \eqref{eq:latest_rate_upper_bound} and \eqref{eq:latest_rate_vs_average}. Both bounds hold uniformly over \(\mathfrak G\), so the two predictors supply the minimax upper bounds in \eqref{eq:observation_minimax_errors}.

\subsubsection{Lower Bounds via Indistinguishable Graph Histories}

If all \(\rho_k\) are zero, the upper bounds already give equality. Otherwise, let \(k_{\max}\) be the greatest \(k\) with \(\rho_k>0\). Put \(w_0=v,w_1,\ldots,w_{k_{\max}-1}\) in the first snapshot, which precedes the historical window since \(t-L\geq1\). Give each \(w_\ell\) for \(1\leq\ell<k_{\max}\) one outgoing edge to \(w_{\ell-1}\). This chain is the entire graph before the window. To put a new arrival at distance \(k\leq k_{\max}\), attach it to \(w_{k-1}\) with a single outgoing edge. Its path to \(v\) consists of this edge followed by the \(k-1\) chain edges, so its distance is exactly \(k\). The construction fixes outgoing edges on arrival and preserves acyclicity.

\paragraph{Aggregation-based observations.}
For each \(k\) with \(\rho_k>0\), choose an integer \(A_k\geq H\rho_k\). For other \(k\) set \(A_k=0\) and add no arrivals. Index the window by \(s_j=t-L+1+j\) for \(j=0,\ldots,L-1\). In the two histories \(+\) and \(-\), let
\[
    m_{s_j}^{(k,+)}(v)=A_k+j\rho_k,\qquad
    m_{s_j}^{(k,-)}(v)=A_k+(L-1-j)\rho_k.
\]
Summing over the window gives
\[
    \begin{aligned}
    \sum_{j=0}^{L-1}m_{s_j}^{(k,+)}(v)
    &=LA_k+\rho_k\sum_{j=0}^{L-1}j\\
    &=LA_k+\frac{\rho_k L(L-1)}{2}\\
    &=\sum_{j=0}^{L-1}m_{s_j}^{(k,-)}(v),
    \end{aligned}
\]
where the final equality uses the reversed indices \(L-1-j\). At each \(k\), the equal totals let us use the same labeled arrivals with the same edges. We vary their arrival steps across the histories, which gives an identical current labeled graph \(G_t\). The shared chain gives \(b(v)=1\) in both. The equal totals also give matching distance-specific averages, and summing the totals over all distances gives matching \(\bar n_t\). Thus every component of \(\mathcal O_t^{\mathrm{agg}}(v)\) agrees.

At step \(t+i\), \(i=1,\ldots,H\), continue the trajectories with
\[
    m_{t+i}^{(k,+)}(v)=A_k+(L-1+i)\rho_k,\qquad
    m_{t+i}^{(k,-)}(v)=A_k-i\rho_k.
\]
The two histories end at \(A_k+(L-1)\rho_k\) and \(A_k\) at time \(t\). The future counts therefore keep the respective step changes \(+\rho_k\) and \(-\rho_k\), including at \(t+1\). They stay nonnegative because \(A_k\geq H\rho_k\). Write \(Y_t^+(v)\) and \(Y_t^-(v)\) for the resulting growth targets. By \eqref{eq:distance_specific_growth},
\[
    \begin{aligned}
    Y_t^+(v)-Y_t^-(v)
    &=\sum_{i=1}^H\sum_{k\geq1}g_\gamma(k)
      \bigl(m_{t+i}^{(k,+)}(v)-m_{t+i}^{(k,-)}(v)\bigr)\\
    &=\sum_{i=1}^H(L-1+2i)\sum_{k\geq1}g_\gamma(k)\rho_k\\
    &=\rho_\gamma\bigl(H(L-1)+H(H+1)\bigr)\\
    &=\rho_\gamma H(L+H).
    \end{aligned}
\]
The observations coincide, so any deterministic predictor gives the same value \(y\) in both cases. Its larger error satisfies
\begin{equation}
    \begin{aligned}
    |Y_t^+(v)-Y_t^-(v)|
    &\leq |Y_t^+(v)-y|+|Y_t^-(v)-y|\\
    &\leq 2\max\{|Y_t^+(v)-y|,\ |Y_t^-(v)-y|\}.
    \end{aligned}
    \label{eq:shared_observation_error}
\end{equation}
The same lower bound applies to every predictor using \(\mathcal O_t^{\mathrm{agg}}(v)\). Thus \(\mathcal R_{\mathrm{agg}}^*\geq \rho_\gamma H(L+H)/2\).

\paragraph{History-aware observations.}
Use the same chain and a single observed history with \(A_k\) arrivals at distance \(k\) at every historical step. The two continuations share this full sequence of labeled snapshots. At \(t+i\), let their counts be \(A_k+i\rho_k\) and \(A_k-i\rho_k\). Both continuations satisfy the variation and nonnegativity requirements. Denoting their growth targets again by \(Y_t^+(v)\) and \(Y_t^-(v)\), we obtain
\[
    \begin{aligned}
    Y_t^+(v)-Y_t^-(v)
    &=\sum_{i=1}^{H}\sum_{k\geq1}g_\gamma(k)
      \bigl((A_k+i\rho_k)-(A_k-i\rho_k)\bigr)\\
    &=2\rho_\gamma\sum_{i=1}^{H}i\\
    &=\rho_\gamma H(H+1).
    \end{aligned}
\]
Every component of \(\mathcal O_t^{\mathrm{hist}}(v)\) agrees, so \eqref{eq:shared_observation_error} gives \(\mathcal R_{\mathrm{hist}}^*\geq\rho_\gamma H(H+1)/2\). Together the upper and lower bounds give \eqref{eq:observation_minimax_errors}, and subtracting the two equalities gives \eqref{eq:aggregation_gap}.

\paragraph{Boundary cases.}
For \(L=1\), the reversed histories coincide, the average gives the latest rate, and both errors are \(\rho_\gamma H(H+1)/2\). For \(\gamma=0\), only \(k=1\) contributes, so the bounds use \(\rho_\gamma=\rho_1\). For \(\gamma=1\), each finite distance has weight one, and finite support keeps the sum of the \(\rho_k\) finite. If \(\rho_\gamma=0\), the importance increment is constant throughout the window and horizon, and both predictors are exact.

\subsection{Proof of Theorem~\ref{thm:impulse_minimax}}
\label{app:impulse_minimax}

Section~\ref{sec:impulse_optimality} requires \(h_t(v)\) and \(x_t(v)\) to be functions of the observation in \eqref{eq:history_observation}. For ACIR, \(G_t\) gives cumulative importance, degrees, and the current neighborhood, while \(b(v)\) gives the target's age. The snapshots give the utilization increments within the window. For a neighbor already present at \(t-L\), every step in the window is available. For a neighbor arriving later, its first snapshot determines its available steps. These counts and windows determine the neighborhood impulse. The average graph growth \(\bar n_t\) is also part of the observation.

Any fixed \(F\in\mathcal F\), with its fitted coefficients held fixed, therefore induces a history-aware rule \(P_F\) whose output equals \(\widehat Y_t^F(v)\) from \eqref{eq:impulse_family_forecasts}. By \eqref{eq:observation_minimax},
\[
    \begin{aligned}
    \mathcal R_{\mathrm{hist}}^*
    &\leq \sup_{\mathcal G\in\mathfrak G}
       |P_F(\mathcal O_t^{\mathrm{hist}}(v))-Y_t(v)|\\
    &=\sup_{\mathcal G\in\mathfrak G}|\widehat Y_t^F(v)-Y_t(v)|.
    \end{aligned}
\]
Taking the infimum over \(F\in\mathcal F\) gives \(\mathcal R_{\mathrm{hist}}^*\leq\mathcal R_{\mathcal F}^*\).

To obtain the reverse inequality, let \(r^I\) be the historical reference in \(h\) and \(x_I\) the importance coordinate of \(x\). Set \(F_0(h)=r^I\), \(F_I(h,x_I)=x_I\), and \(F_q(h,x_q)=0\) for \(q\ne I\). Each response satisfies \(F_q(h,0)=0\). Using \eqref{eq:importance_impulse}, the score at the observed features becomes
\[
    \begin{aligned}
    F(h_t(v),x_t(v))
    &=r_t^I(v)+x_t^I(v)\\
    &=r_t^I(v)+\bigl(\log(1+H\Delta I_t(v))-r_t^I(v)\bigr)\\
    &=\log(1+H\Delta I_t(v)).
    \end{aligned}
\]
The importance increment is nonnegative by \eqref{eq:distance_specific_growth}. Thus the score is nonnegative, and the exponential in \eqref{eq:impulse_family_forecasts} gives \(\widehat Y_t^F(v)=H\Delta I_t(v)\). The risk of this one member of \(\mathcal F\) bounds \(\mathcal R_{\mathcal F}^*\) from above:
\[
    \begin{aligned}
    \mathcal R_{\mathcal F}^*
    &\leq\sup_{\mathcal G\in\mathfrak G}|H\Delta I_t(v)-Y_t(v)|\\
    &\leq\frac{\rho_\gamma H(H+1)}{2}
      =\mathcal R_{\mathrm{hist}}^*.
    \end{aligned}
\]
The last line uses \eqref{eq:latest_rate_upper_bound} and \eqref{eq:observation_minimax_errors}. This proves \eqref{eq:impulse_minimax_error}. For \(\rho_\gamma>0\), cancelling the common factor \(\rho_\gamma H/2\) gives
\[
    \frac{\mathcal R_{\mathcal F}^*}{\mathcal R_{\mathrm{agg}}^*}
    =\frac{\rho_\gamma H(H+1)/2}{\rho_\gamma H(L+H)/2}
    =\frac{H+1}{L+H},
\]
which is below one for \(L>1\).

\subsection{Proof of Corollary~\ref{cor:finite_horizon}}
\label{app:finite_horizon}

Insert the latest-rate forecast \(H\Delta I_t(v)\) into the error and apply the triangle inequality:
\[
    \begin{aligned}
    |\widehat Y_t^F(v)-Y_t(v)|
    &=\left|(\widehat Y_t^F(v)-H\Delta I_t(v))+(H\Delta I_t(v)-Y_t(v))\right|\\
    &\leq|\widehat Y_t^F(v)-H\Delta I_t(v)|+|H\Delta I_t(v)-Y_t(v)|\\
    &\leq\epsilon_t(v)+\mathcal R_{\mathcal F}^*.
    \end{aligned}
\]
The last line uses the definition \eqref{eq:latest_rate_deviation} for the first term and \eqref{eq:latest_rate_upper_bound} together with \eqref{eq:impulse_minimax_error} for the second. This proves \eqref{eq:finite_horizon_growth}.

For any nonnegative \(a\) and \(b\), monotonicity of the logarithm gives
\[
    \begin{aligned}
    |\log(1+a)-\log(1+b)|
    &=\log\!\left(\frac{1+\max(a,b)}{1+\min(a,b)}\right)\\
    &=\log\!\left(1+\frac{|a-b|}{1+\min(a,b)}\right)\\
    &\leq\log(1+|a-b|),
    \end{aligned}
\]
where the denominator of the fraction in the second line is at least one. From \eqref{eq:signed_surprise} and \eqref{eq:impulse_family_forecasts}, the historical reference is subtracted from both log growth values. Hence
\[
    \begin{aligned}
    |\widehat S_t^F(v)-S_t(v)|
    &=\left|(\log(1+\widehat Y_t^F(v))-r_t^I(v))
      -(\log(1+Y_t(v))-r_t^I(v))\right|\\
    &=|\log(1+\widehat Y_t^F(v))-\log(1+Y_t(v))|\\
    &\leq\log(1+|\widehat Y_t^F(v)-Y_t(v)|)\\
    &\leq\log(1+\epsilon_t(v)+\mathcal R_{\mathcal F}^*).
    \end{aligned}
\]
This is \eqref{eq:finite_horizon_surprise}.

Finally, take the supremum in \eqref{eq:finite_horizon_growth}. Under the strict condition in \eqref{eq:uniform_deviation},
\[
    \begin{aligned}
    \sup_{\mathcal G\in\mathfrak G}|\widehat Y_t^F(v)-Y_t(v)|
    &\leq\mathcal R_{\mathcal F}^*+\sup_{\mathcal G\in\mathfrak G}\epsilon_t(v)\\
    &<\mathcal R_{\mathcal F}^*+\frac{\rho_\gamma H(L-1)}{2}\\
    &=\mathcal R_{\mathrm{agg}}^*,
    \end{aligned}
\]
where the last line follows from \eqref{eq:impulse_minimax_error} and \eqref{eq:aggregation_gap}.

\subsection{Proof of Proposition~\ref{prop:minimal_explanation}}
\label{app:minimal_explanation}

Using the predictor in \eqref{eq:impulse_family} and the contributions in \eqref{eq:surprise_contributions}, the projected forecast has the following form.
\[
    \begin{aligned}
    \widehat S
    &=[F(h,x)]_+-r^I\\
    &=\max\left\{0,\ F_0(h)+\sum_{q=1}^M F_q(h,x_q)\right\}-r^I\\
    &=\max\left\{-r^I,\ F_0(h)-r^I+\sum_{q=1}^M F_q(h,x_q)\right\}\\
    &=\max\left\{-r^I,\ c_0+\sum_{q=1}^M c_q\right\}.
    \end{aligned}
\]

Let \(J\) be a subset of the indices whose contributions are positive. Write \(\widehat S_J\) for the forecast formed by keeping the context, the negative impulses, and the positive impulses in \(J\), and setting the other positive inputs to zero. The normalization in \eqref{eq:impulse_family} removes exactly the omitted terms. Terms with \(c_q=0\) have no effect. By \eqref{eq:projected_surprise_decomposition},
\[
    \begin{aligned}
    \widehat S_J
    &=\max\left\{-r^I,\ c_0+\sum_{q:c_q<0}c_q+\sum_{q\in J}c_q\right\}\\
    &=\max\left\{-r^I,\ c_{\mathrm{base}}+\sum_{q\in J}c_q\right\}.
    \end{aligned}
\]
Since \(-r^I\leq0\), the forecast stays positive exactly when \(c_{\mathrm{base}}+\sum_{q\in J}c_q>0\).

For a nonempty set \(J\) of size \(k\), let \(i_1<\cdots<i_k\) be the ranks of its contributions in the descending order \(c_{(1)},\ldots,c_{(p)}\). Since \(i_j\geq j\), we have \(c_{(i_j)}\leq c_{(j)}\). Summing these inequalities gives
\[
    \sum_{q\in J}c_q=\sum_{j=1}^k c_{(i_j)}\leq\sum_{j=1}^k c_{(j)} .
\]
For \(k=0\) both sums are zero. At every \(k\), selecting the \(k\) largest positive contributions attains the right-hand side.

Taking all \(p\) positive contributions recovers the original positive forecast, so the set in \eqref{eq:minimal_explanation} is nonempty. For every \(k<k^*\) and every set \(J\) of size \(k\),
\[
    c_{\mathrm{base}}+\sum_{q\in J}c_q
    \leq c_{\mathrm{base}}+\sum_{j=1}^k c_{(j)}
    \leq 0.
\]
For the \(k^*\) largest contributions, the sum together with \(c_{\mathrm{base}}\) is strictly positive by \eqref{eq:minimal_explanation}. This proves sufficiency and minimality, including \(k^*=0\).

\section{Additional Experiments and Details}
\label{app:additional_experiments}

\subsection{Dataset Construction}
\label{app:dataset_construction}

These are the four graphs summarized in Table~\ref{tab:dataset_statistics}.

\subsubsection{Scientific Citation Networks}

We use the SNAP HepTh~\cite{snaphepth} and HepPh~\cite{snaphepph} networks. We decode each paper's observation month from its legacy arXiv accession identifier. The pilot retains every observed paper through the first complete month in which the prefix reaches 5,000 papers. We remove duplicate edges, self-loops, same-month citations, and edges that cite a later month. The candidate set retains papers left isolated by filtering. The \href{https://github.com/gjtjwns06-ui/metamath-impact-pilot/blob/d3302b0dbf0fb550fc011e61be7943cc7b3bd1cf/experiments/hep_surprise/input_manifest.json}{pinned input manifest} supplies the original and normalized input hashes.

\subsubsection{Formal Mathematical Knowledge}

We take the latest \texttt{set.mm}-changing first-parent revision of the \texttt{develop} branch visible at each UTC month-end from May 2015 through April 2020~\cite{metamathmonthly2020}. At the first snapshot, the pilot sampled 600 labels with high direct use and 1,200 labels selected by a deterministic hash. Collapsing duplicate formal signatures leaves 1,796 initial signatures. At later snapshots, we retain first-observed complete theorem labels, with exact matching signatures treated as aliases. A retained theorem points to the retained prerequisites in its first observed proof. The graph is a sampled monthly reconstruction and can omit proofs that appear and disappear between month-end observations. The \href{https://github.com/gjtjwns06-ui/metamath-impact-pilot/blob/f8336abed34fb1b5e0f35d97db5ed58b26170959/results/monthly_ablation_60/input/metamath/provenance.json}{Metamath provenance} records the exact revision and file blob for each snapshot.

\subsubsection{Biological Knowledge}

We use the latest official release in each month from the Gene Ontology archive~\cite{goarchive2018}, covering the releases from 2014-01-01 to 2018-12-01. At each term's first active observation, we retain its explicit active \texttt{is\_a} parents. The graph includes biological process, molecular function, and cellular component terms. Terms and outgoing dependencies persist after term revision or obsoletion. The \href{https://github.com/gjtjwns06-ui/metamath-impact-pilot/blob/f8336abed34fb1b5e0f35d97db5ed58b26170959/results/monthly_ablation_60/input/gene_ontology/provenance.json}{GO provenance} records the date, source URL, and hash of each of the 60 releases.

\subsubsection{Graph Versions}

Table~\ref{tab:construction_details} records the inputs. The Metamath and GO graphs retain same-month dependencies, including those between terms or theorems in the initial cohort. Both pass the directed acyclicity check. In all four graphs, items in the initial snapshot are left-censored. Their recorded age starts at the first observation, and any accumulated use visible at that snapshot is excluded from the monthly rate estimate in \eqref{eq:historical_window}.

\begin{table}[!htbp]
    \centering
    \caption{Frozen input versions. Same-month edge counts include dependencies within the initial cohort.}
    \label{tab:construction_details}
    \small
    \setlength{\tabcolsep}{4pt}
    \begin{tabular}{@{}llrr@{}}
        \toprule
        Dataset & Version ID & Mean out-degree & Same-month edges\\
        \midrule
        HepTh    & \texttt{hepth\_monthly\_pilot\_1992-01\_1995-01} & 2.65 & 0\\
        HepPh    & \texttt{hepph\_monthly\_pilot\_1992-03\_1995-03} & 2.94 & 0\\
        Metamath & \texttt{metamath\_monthly\_60\_2015-05\_2020-04} & 15.89 & 38,250\\
        GO       & \texttt{go\_is\_a\_monthly\_60\_2014-01\_2018-12} & 1.66 & 66,390\\
        \bottomrule
    \end{tabular}
\end{table}

\FloatBarrier

\subsection{Experimental Protocol and Implementation}
\label{app:experimental_protocol}

The following details supplement the evaluation in Section~\ref{sec:experimental_setup}.

\subsubsection{Chronological Splits}

The archived month index \(t_0=t-1\) is zero-based. Let \(c_{\mathrm{tr}}\) and \(c_{\mathrm{val}}\) be the archive's training and validation cutoffs, and \(T_0\) the final month index. An eligible origin has at least 100 candidates and its future horizon ends within its split. The archive uses:
\begin{align*}
    &L\leq t_0,\quad t_0+H\leq c_{\mathrm{tr}}
          &&\text{for training},\\
    &\max(L,c_{\mathrm{tr}})\leq t_0,\quad t_0+H\leq c_{\mathrm{val}}
          &&\text{for validation},\\
    &\max(L,c_{\mathrm{val}})\leq t_0,\quad t_0+H\leq T_0
          &&\text{for testing}.
\end{align*}
At test time, each predictor uses the observed graph history through the origin and keeps its fitted parameters fixed. Table~\ref{tab:split_cutoffs} gives the cutoffs and default dates. Table~\ref{tab:origin_counts} gives the number of eligible origins in each split.

\begin{table}[!htbp]
    \centering
    \caption{Zero-based split cutoffs and default test-origin dates.}
    \label{tab:split_cutoffs}
    \small
    \begin{tabular}{@{}lrrrl@{}}
        \toprule
        Dataset & \(c_{\mathrm{tr}}\) & \(c_{\mathrm{val}}\) & \(T_0\) & Default test origins\\
        \midrule
        HepTh    & 21 & 28 & 36 & May to October 1994\\
        HepPh    & 21 & 28 & 36 & July to December 1994\\
        Metamath & 30 & 40 & 59 & September 2018 to January 2020\\
        GO       & 30 & 40 & 59 & May 2017 to September 2018\\
        \bottomrule
    \end{tabular}
\end{table}

\begin{table}[!htbp]
    \centering
    \caption{Training, validation, and test origins by configuration. The distance-discount sweep retains the default split.}
    \label{tab:origin_counts}
    \small
    \begin{tabular}{@{}lcc@{}}
        \toprule
        Configuration & HepTh and HepPh & Metamath and GO\\
        \midrule
        Default & 13 / 5 / 6 & 22 / 8 / 17\\
        \(L=3\) & 16 / 5 / 6 & 25 / 8 / 17\\
        \(L=12\) & 7 / 5 / 6 & 16 / 8 / 17\\
        \(H=1\) & 15 / 7 / 8 & 24 / 10 / 19\\
        \(H=6\) & 10 / 2 / 3 & 19 / 5 / 14\\
        Distance-discount sweep & 13 / 5 / 6 & 22 / 8 / 17\\
        \bottomrule
    \end{tabular}
\end{table}

\subsubsection{Model Implementations}

Historical Mean forecasts \(B_t(v)\), giving zero predicted surprise. Linear Trend fits an intercept and slope to the available importance increments at each origin. It extrapolates the average future increment, clips it to zero if negative, and multiplies it by \(H\). A single available observation gives a zero slope.

Latest Rate (LR) uses the increment \(\Delta I_t(v)\) observed between \(G_{t-1}\) and \(G_t\). At each test origin it forecasts
\[
    \widehat Y_t^{\mathrm{LR}}(v)=H\Delta I_t(v),\qquad
    \widehat S_t^{\mathrm{LR}}(v)=\log(1+H\Delta I_t(v))-\log(1+B_t(v))=x_t^I(v).
\]
This deterministic rule has no fitted parameters. The absolute growth error guarantee in Theorem~\ref{thm:impulse_minimax} assumes a complete historical window and bounded variation. In the experiments we apply LR to every candidate admitted by the common evaluation protocol, using the same available-history reference \(B_t(v)\) as the other methods.
At fixed \(H\) and \(\gamma\), the LR growth forecast is independent of \(L\). The shared log reference cancels from the squared surprise error, so LR has the same mean MSE across the three values of \(L\) on the common test origins. The reference still affects the surprise ranking.

Preferential Attachment distributes the forecast total in proportion to \(D_t(v)+1\). PageRank distributes it according to the normalized PageRank of the observed directed graph, with damping \(0.85\), uniform teleportation, and uniform redistribution of dangling mass. Both methods share a volume forecast: the recent total importance increment across all nodes is scaled by \(H/L\) and a training-only multiplier. The multiplier is the ratio of the mean realized to the mean extrapolated growth per candidate across training origins. The implementation uses one when the extrapolated mean is zero.

GraphSAGE combines each node's features with separate means over incoming and outgoing neighbors. It uses two layers of width 32 and dropout \(0.1\) after the first layer. TGN processes monthly events, averages received messages for its gated recurrent unit (GRU) update~\cite{cho2014rnn}, and applies temporal encoding and attention to up to ten recent interactions. Both use Adam~\cite{kingma2015adam} with learning rate \(10^{-3}\). The objective is squared error in \(\log(1+Y_t(v))\) with uniform node weights within origins and equal total weights across origins. We select the checkpoint with the lowest validation log-importance MSE and keep its weights fixed at test time. TGN updates its state using events observed through the forecast origin.

ACIR uses the 14 features in \eqref{eq:acir_features} and the origin-balanced objective in \eqref{eq:acir_objective}. Its float64 singular-value-decomposition fit uses training-only weighted standardization and drops constant columns. The forecast applies the nonnegative projection and subtracts the shared reference as in \eqref{eq:acir_forecasts}.

\subsubsection{Metric Aggregation and Uncertainty}

The evaluator uses all nodes observed at each test origin. It scores realized and forecast surprise with the same \(B_t(v)\). For SCR it orders scores from highest to lowest and breaks ties using ascending SHA-256 keys. The keys use the archived dataset identifier, zero-based origin, node identifier, and distinct namespaces for actual and predicted scores. The prediction ranking is shared across the three retrieval budgets. In Metamath at \(H=1\), MSE uses all 19 test origins. Each SCR uses 18 because the oracle gain is zero in December 2018.

For an origin-level metric \(M_t\), let \(\mathcal T_M\) denote its eligible test origins. The tables report its mean \(\bar M\) and sample standard deviation \(s_M\),
\begin{align*}
    \bar M&=\frac{1}{|\mathcal T_M|}\sum_{t\in\mathcal T_M}M_t,\\
    s_M&=\left[\frac{1}{|\mathcal T_M|-1}
            \sum_{t\in\mathcal T_M}(M_t-\bar M)^2\right]^{1/2}.
\end{align*}
The figures show the means and express SCR as a percentage. The tables keep SCR as a ratio.

The accompanying CSVs also retain model-mean 95\% intervals. These use percentile intervals from a circular block bootstrap~\cite{politis1991circular} over origin-level scores, with block length \(\max(2,H)\) to reflect overlapping forecast horizons. The Hep intervals enumerate block starts. The Metamath and GO intervals use the original resampling scheme, including the calendar-block treatment that retains spacing and omits the undefined December 2018 score for Metamath SCR at \(H=1\). The same procedures apply to LR. Intervals require at least two blocks. Consequently, the 64 model-mean intervals for the citation graphs at \(H=6\) are unavailable and the results retain their mean and SD.

The archived paired intervals compare ACIR with the six original baselines by resampling score differences at common origins. A positive difference favors ACIR, so for MSE the difference is the baseline error minus ACIR's error. Bonferroni adjustment for those comparisons uses separate families of 48 per configuration for HepTh/HepPh and Metamath/GO. The model-mean and paired intervals describe uncertainty across test origins.

\subsubsection{Computational Environment and Reproducibility}

\begin{table}[!htbp]
    \centering
    \caption{Archived execution environments. GPU use applies to the citation neural models.}
    \label{tab:archived_environments}
    \small
    \begin{tabular}{@{}lcc@{}}
        \toprule
         & HepTh and HepPh & Metamath and GO\\
        \midrule
        Python & 3.10.12 & 3.12.3\\
        PyTorch & \texttt{2.5.1+cu124} & \texttt{2.5.1+cpu}\\
        NumPy & 2.1.3 & 2.5.5\\
        Neural model device & RTX 4090 & CPU\\
        CPU threads & 4 & 4\\
        \bottomrule
    \end{tabular}
\end{table}

The \href{https://github.com/gjtjwns06-ui/metamath-impact-pilot/tree/d3302b0dbf0fb550fc011e61be7943cc7b3bd1cf/experiments/hep_surprise}{citation archive (\texttt{d3302b0})} and the \href{https://github.com/gjtjwns06-ui/metamath-impact-pilot/tree/f8336abed34fb1b5e0f35d97db5ed58b26170959/results/monthly_ablation_60}{Metamath and GO archive (\texttt{f8336ab})} share the \href{https://github.com/gjtjwns06-ui/metamath-impact-pilot/tree/aa2c24d6f3cf31c49a05c58b2c76102771ffb9f6/temporal_surprise}{implementation at \texttt{aa2c24d}}. The editing kit preserves the full commit hashes, monthly scores, full-precision aggregates, exact origin indices, and scripts for regenerating the figures from these records.
LR uses the same graph and evaluation implementation and is scored on CPU. The editing kit includes LR's origin-level scores and full-precision aggregates.

\FloatBarrier

\subsection{Distance Discount Sensitivity}
\label{app:gamma_sweep}

Figure~\ref{fig:sweep_gamma} uses the default split in Table~\ref{tab:origin_counts} for every value of \(\gamma\), with the same test origins throughout the sweep within each graph. Appendix~\ref{app:complete_results} gives the per-method scores. Its default rows report the results for \(\gamma=0.5\).

\subsection{Complete Experimental Results}
\label{app:complete_results}

These tables expand the summary in Section~\ref{sec:forecasting_performance}.

Tables~\ref{tab:all_hepth}--\ref{tab:all_gene_ontology} report mean \(\pm\) sample standard deviation across eligible test origins for every dataset, setting, and method. Values are rounded to four decimal places. Bold marks the best mean before rounding. Lower MSE and higher SCR are preferred. SCR is reported as a ratio. The default is \((L,H,\gamma)=(6,3,0.5)\). HM and LT denote Historical Mean and Linear Trend. PA and PR denote Preferential Attachment and PageRank. LR denotes Latest Rate.

For Metamath at \(H=1\), MSE uses 19 test origins and SCR uses 18. The accompanying CSVs retain the full-precision scores and available model-mean confidence intervals.
\begingroup
\small
\setlength{\tabcolsep}{4pt}
\setlength{\LTpre}{0.5\baselineskip}
\setlength{\LTpost}{0.5\baselineskip}
\begin{longtable}{@{}llrrrr@{}}
\caption{Complete results for HepTh.}\label{tab:all_hepth}\\
\toprule
Setting & Method & MSE $\downarrow$ & SCR@25$^+$ $\uparrow$ & SCR@50$^+$ $\uparrow$ & SCR@100$^+$ $\uparrow$\\
\midrule
\endfirsthead
\multicolumn{6}{@{}l@{}}{\emph{Table~\thetable{} continued, HepTh.}}\\
\toprule
Setting & Method & MSE $\downarrow$ & SCR@25$^+$ $\uparrow$ & SCR@50$^+$ $\uparrow$ & SCR@100$^+$ $\uparrow$\\
\midrule
\endhead
\multicolumn{6}{r}{Continued on next page}\\
\endfoot
\bottomrule
\endlastfoot
Default & HM & 0.1937 $\pm$ 0.0205 & 0.1218 $\pm$ 0.0511 & 0.1188 $\pm$ 0.0143 & 0.1417 $\pm$ 0.0178\\*
 & LT & 0.3303 $\pm$ 0.0303 & 0.1104 $\pm$ 0.0642 & 0.1412 $\pm$ 0.0673 & 0.1803 $\pm$ 0.0551\\*
 & GraphSAGE & 0.3941 $\pm$ 0.0471 & 0.1501 $\pm$ 0.0295 & 0.1599 $\pm$ 0.0170 & 0.1948 $\pm$ 0.0201\\*
 & TGN & 0.2258 $\pm$ 0.0260 & 0.1660 $\pm$ 0.0544 & 0.1943 $\pm$ 0.0227 & 0.2054 $\pm$ 0.0290\\*
 & PA & 0.3784 $\pm$ 0.0290 & \textbf{0.2170} $\pm$ 0.0441 & 0.2096 $\pm$ 0.0219 & 0.2241 $\pm$ 0.0318\\*
 & PR & 0.5876 $\pm$ 0.0536 & 0.1946 $\pm$ 0.0440 & 0.1784 $\pm$ 0.0169 & 0.2092 $\pm$ 0.0238\\*
 & LR & 0.3408 $\pm$ 0.0454 & 0.1336 $\pm$ 0.0569 & 0.1390 $\pm$ 0.0351 & 0.1709 $\pm$ 0.0228\\*
 & ACIR (Ours) & \textbf{0.1710} $\pm$ 0.0102 & 0.2072 $\pm$ 0.0637 & \textbf{0.2269} $\pm$ 0.0566 & \textbf{0.2632} $\pm$ 0.0661\\
\midrule
$L=3$ & HM & 0.2200 $\pm$ 0.0254 & 0.1205 $\pm$ 0.0517 & 0.1156 $\pm$ 0.0171 & 0.1360 $\pm$ 0.0203\\*
 & LT & 0.5244 $\pm$ 0.0806 & 0.0785 $\pm$ 0.0266 & 0.0867 $\pm$ 0.0253 & 0.0994 $\pm$ 0.0149\\*
 & GraphSAGE & 0.3783 $\pm$ 0.0496 & 0.2283 $\pm$ 0.0928 & 0.2598 $\pm$ 0.1062 & 0.3077 $\pm$ 0.0805\\*
 & TGN & 0.3945 $\pm$ 0.0563 & \textbf{0.3428} $\pm$ 0.0589 & 0.3309 $\pm$ 0.0590 & 0.3257 $\pm$ 0.0691\\*
 & PA & 0.3465 $\pm$ 0.0203 & 0.3044 $\pm$ 0.0643 & 0.3285 $\pm$ 0.0510 & 0.3274 $\pm$ 0.0349\\*
 & PR & 0.5395 $\pm$ 0.0149 & 0.2712 $\pm$ 0.0184 & 0.2711 $\pm$ 0.0269 & 0.2699 $\pm$ 0.0154\\*
 & LR & 0.3408 $\pm$ 0.0454 & 0.0819 $\pm$ 0.0399 & 0.0820 $\pm$ 0.0343 & 0.1034 $\pm$ 0.0171\\*
 & ACIR (Ours) & \textbf{0.1825} $\pm$ 0.0100 & 0.3234 $\pm$ 0.0768 & \textbf{0.3565} $\pm$ 0.0557 & \textbf{0.3728} $\pm$ 0.0613\\
\midrule
$L=12$ & HM & 0.2063 $\pm$ 0.0305 & 0.1300 $\pm$ 0.0507 & 0.1292 $\pm$ 0.0177 & 0.1539 $\pm$ 0.0169\\*
 & LT & 0.2503 $\pm$ 0.0159 & 0.1152 $\pm$ 0.0714 & 0.1714 $\pm$ 0.0814 & 0.2985 $\pm$ 0.0609\\*
 & GraphSAGE & 0.3251 $\pm$ 0.0345 & 0.1463 $\pm$ 0.0223 & 0.1558 $\pm$ 0.0270 & 0.1654 $\pm$ 0.0227\\*
 & TGN & 0.3347 $\pm$ 0.0475 & 0.0808 $\pm$ 0.0524 & 0.0872 $\pm$ 0.0336 & 0.1006 $\pm$ 0.0277\\*
 & PA & 0.4000 $\pm$ 0.0219 & 0.1314 $\pm$ 0.0335 & 0.1428 $\pm$ 0.0191 & 0.1491 $\pm$ 0.0145\\*
 & PR & 0.6178 $\pm$ 0.0427 & 0.1125 $\pm$ 0.0295 & 0.1312 $\pm$ 0.0110 & 0.1396 $\pm$ 0.0137\\*
 & LR & 0.3408 $\pm$ 0.0454 & 0.1829 $\pm$ 0.0926 & 0.1878 $\pm$ 0.0688 & 0.2220 $\pm$ 0.0462\\*
 & ACIR (Ours) & \textbf{0.1836} $\pm$ 0.0142 & \textbf{0.2761} $\pm$ 0.0351 & \textbf{0.3051} $\pm$ 0.0450 & \textbf{0.3552} $\pm$ 0.0578\\
\midrule
$H=1$ & HM & 0.0814 $\pm$ 0.0118 & 0.0725 $\pm$ 0.0419 & 0.0710 $\pm$ 0.0237 & 0.0935 $\pm$ 0.0265\\*
 & LT & 0.1141 $\pm$ 0.0066 & 0.1768 $\pm$ 0.0773 & \textbf{0.1896} $\pm$ 0.0489 & 0.1999 $\pm$ 0.0401\\*
 & GraphSAGE & 0.1083 $\pm$ 0.0148 & 0.1619 $\pm$ 0.1003 & 0.1531 $\pm$ 0.0746 & 0.1662 $\pm$ 0.0627\\*
 & TGN & 0.1163 $\pm$ 0.0260 & 0.0722 $\pm$ 0.0622 & 0.0863 $\pm$ 0.0436 & 0.1151 $\pm$ 0.0179\\*
 & PA & 0.1298 $\pm$ 0.0170 & \textbf{0.1805} $\pm$ 0.0736 & 0.1740 $\pm$ 0.0464 & 0.1901 $\pm$ 0.0449\\*
 & PR & 0.1809 $\pm$ 0.0277 & 0.1476 $\pm$ 0.0365 & 0.1476 $\pm$ 0.0402 & 0.1504 $\pm$ 0.0324\\*
 & LR & 0.1212 $\pm$ 0.0114 & 0.1589 $\pm$ 0.0650 & 0.1776 $\pm$ 0.0643 & 0.1986 $\pm$ 0.0548\\*
 & ACIR (Ours) & \textbf{0.0799} $\pm$ 0.0080 & 0.1639 $\pm$ 0.0872 & 0.1894 $\pm$ 0.0961 & \textbf{0.2232} $\pm$ 0.0956\\
\midrule
$H=6$ & HM & 0.3895 $\pm$ 0.0171 & 0.2010 $\pm$ 0.0594 & 0.1816 $\pm$ 0.0319 & 0.2032 $\pm$ 0.0454\\*
 & LT & 0.6472 $\pm$ 0.0539 & 0.0767 $\pm$ 0.0671 & 0.1192 $\pm$ 0.0695 & 0.1496 $\pm$ 0.0524\\*
 & GraphSAGE & 0.6667 $\pm$ 0.0166 & 0.2199 $\pm$ 0.0131 & 0.2457 $\pm$ 0.0236 & 0.2942 $\pm$ 0.0192\\*
 & TGN & 0.6554 $\pm$ 0.0150 & 0.2490 $\pm$ 0.0381 & 0.2536 $\pm$ 0.0303 & 0.2728 $\pm$ 0.0092\\*
 & PA & 0.8830 $\pm$ 0.0830 & \textbf{0.2741} $\pm$ 0.0490 & \textbf{0.2833} $\pm$ 0.0303 & \textbf{0.2969} $\pm$ 0.0219\\*
 & PR & 1.3611 $\pm$ 0.1246 & 0.2324 $\pm$ 0.0209 & 0.2566 $\pm$ 0.0343 & 0.2525 $\pm$ 0.0102\\*
 & LR & 0.6366 $\pm$ 0.0406 & 0.1756 $\pm$ 0.0575 & 0.1593 $\pm$ 0.0430 & 0.1773 $\pm$ 0.0423\\*
 & ACIR (Ours) & \textbf{0.3305} $\pm$ 0.0098 & 0.2046 $\pm$ 0.0311 & 0.2540 $\pm$ 0.0574 & 0.2903 $\pm$ 0.0367\\
\midrule
$\gamma=0$ & HM & 0.2043 $\pm$ 0.0066 & 0.1066 $\pm$ 0.0479 & 0.1008 $\pm$ 0.0205 & 0.1112 $\pm$ 0.0173\\*
 & LT & 0.3620 $\pm$ 0.0187 & 0.0726 $\pm$ 0.0549 & 0.0831 $\pm$ 0.0441 & 0.0969 $\pm$ 0.0419\\*
 & GraphSAGE & 0.2171 $\pm$ 0.0139 & 0.1202 $\pm$ 0.0588 & 0.1504 $\pm$ 0.0462 & 0.1971 $\pm$ 0.0266\\*
 & TGN & 0.1977 $\pm$ 0.0053 & 0.2307 $\pm$ 0.0627 & 0.2036 $\pm$ 0.0295 & \textbf{0.2276} $\pm$ 0.0575\\*
 & PA & 0.2700 $\pm$ 0.0089 & 0.2595 $\pm$ 0.0877 & 0.2370 $\pm$ 0.0549 & 0.2259 $\pm$ 0.0387\\*
 & PR & 0.3030 $\pm$ 0.0042 & 0.1952 $\pm$ 0.0418 & 0.1841 $\pm$ 0.0281 & 0.1712 $\pm$ 0.0425\\*
 & LR & 0.3506 $\pm$ 0.0235 & 0.0737 $\pm$ 0.0580 & 0.0905 $\pm$ 0.0327 & 0.1123 $\pm$ 0.0155\\*
 & ACIR (Ours) & \textbf{0.1731} $\pm$ 0.0066 & \textbf{0.2711} $\pm$ 0.0740 & \textbf{0.2610} $\pm$ 0.0439 & 0.2243 $\pm$ 0.0539\\
\midrule
$\gamma=0.25$ & HM & 0.1780 $\pm$ 0.0097 & 0.1154 $\pm$ 0.0498 & 0.1093 $\pm$ 0.0183 & 0.1259 $\pm$ 0.0179\\*
 & LT & 0.3318 $\pm$ 0.0226 & 0.0875 $\pm$ 0.0628 & 0.1120 $\pm$ 0.0562 & 0.1316 $\pm$ 0.0477\\*
 & GraphSAGE & 0.2775 $\pm$ 0.0303 & 0.1383 $\pm$ 0.0102 & 0.1374 $\pm$ 0.0223 & 0.1603 $\pm$ 0.0173\\*
 & TGN & 0.1864 $\pm$ 0.0123 & 0.1480 $\pm$ 0.0518 & 0.1921 $\pm$ 0.0407 & 0.1937 $\pm$ 0.0309\\*
 & PA & 0.2672 $\pm$ 0.0099 & \textbf{0.2037} $\pm$ 0.0328 & \textbf{0.2175} $\pm$ 0.0334 & 0.2338 $\pm$ 0.0297\\*
 & PR & 0.3759 $\pm$ 0.0179 & 0.1796 $\pm$ 0.0326 & 0.1773 $\pm$ 0.0277 & 0.1700 $\pm$ 0.0260\\*
 & LR & 0.3157 $\pm$ 0.0298 & 0.0956 $\pm$ 0.0396 & 0.1112 $\pm$ 0.0238 & 0.1392 $\pm$ 0.0110\\*
 & ACIR (Ours) & \textbf{0.1592} $\pm$ 0.0055 & 0.2005 $\pm$ 0.0465 & 0.2063 $\pm$ 0.0501 & \textbf{0.2420} $\pm$ 0.0642\\
\midrule
$\gamma=0.75$ & HM & 0.2281 $\pm$ 0.0341 & 0.1320 $\pm$ 0.0530 & 0.1307 $\pm$ 0.0128 & 0.1561 $\pm$ 0.0155\\*
 & LT & 0.3476 $\pm$ 0.0410 & 0.1371 $\pm$ 0.0639 & 0.1713 $\pm$ 0.0745 & 0.2189 $\pm$ 0.0630\\*
 & GraphSAGE & 0.3674 $\pm$ 0.0429 & 0.2051 $\pm$ 0.0681 & 0.2080 $\pm$ 0.0507 & 0.2133 $\pm$ 0.0364\\*
 & TGN & 0.2983 $\pm$ 0.0463 & 0.1773 $\pm$ 0.0476 & 0.1743 $\pm$ 0.0211 & 0.2162 $\pm$ 0.0212\\*
 & PA & 0.6075 $\pm$ 0.0705 & \textbf{0.2534} $\pm$ 0.0613 & 0.2305 $\pm$ 0.0321 & 0.2413 $\pm$ 0.0309\\*
 & PR & 0.9562 $\pm$ 0.1184 & 0.2054 $\pm$ 0.0214 & 0.1952 $\pm$ 0.0121 & 0.2186 $\pm$ 0.0108\\*
 & LR & 0.3909 $\pm$ 0.0677 & 0.1720 $\pm$ 0.0811 & 0.1699 $\pm$ 0.0526 & 0.1962 $\pm$ 0.0366\\*
 & ACIR (Ours) & \textbf{0.1940} $\pm$ 0.0160 & 0.2332 $\pm$ 0.0685 & \textbf{0.2593} $\pm$ 0.0670 & \textbf{0.2942} $\pm$ 0.0609\\
\midrule
$\gamma=1$ & HM & 0.2741 $\pm$ 0.0501 & 0.1415 $\pm$ 0.0527 & 0.1407 $\pm$ 0.0106 & 0.1658 $\pm$ 0.0128\\*
 & LT & 0.3784 $\pm$ 0.0560 & 0.1675 $\pm$ 0.0739 & 0.2079 $\pm$ 0.0872 & 0.2614 $\pm$ 0.0722\\*
 & GraphSAGE & 0.4554 $\pm$ 0.0584 & 0.2162 $\pm$ 0.0947 & 0.2285 $\pm$ 0.0663 & 0.2223 $\pm$ 0.0428\\*
 & TGN & 0.3861 $\pm$ 0.0677 & 0.2049 $\pm$ 0.0510 & 0.1915 $\pm$ 0.0249 & 0.2162 $\pm$ 0.0329\\*
 & PA & 0.9970 $\pm$ 0.1445 & 0.2491 $\pm$ 0.0886 & 0.2394 $\pm$ 0.0333 & 0.2457 $\pm$ 0.0360\\*
 & PR & 1.5305 $\pm$ 0.2238 & 0.2113 $\pm$ 0.0447 & 0.2057 $\pm$ 0.0144 & 0.2236 $\pm$ 0.0136\\*
 & LR & 0.4585 $\pm$ 0.0953 & 0.2319 $\pm$ 0.1113 & 0.2232 $\pm$ 0.0629 & 0.2303 $\pm$ 0.0531\\*
 & ACIR (Ours) & \textbf{0.2246} $\pm$ 0.0229 & \textbf{0.2544} $\pm$ 0.0526 & \textbf{0.2899} $\pm$ 0.0590 & \textbf{0.3273} $\pm$ 0.0607\\
\end{longtable}

\begin{longtable}{@{}llrrrr@{}}
\caption{Complete results for HepPh.}\label{tab:all_hepph}\\
\toprule
Setting & Method & MSE $\downarrow$ & SCR@25$^+$ $\uparrow$ & SCR@50$^+$ $\uparrow$ & SCR@100$^+$ $\uparrow$\\
\midrule
\endfirsthead
\multicolumn{6}{@{}l@{}}{\emph{Table~\thetable{} continued, HepPh.}}\\
\toprule
Setting & Method & MSE $\downarrow$ & SCR@25$^+$ $\uparrow$ & SCR@50$^+$ $\uparrow$ & SCR@100$^+$ $\uparrow$\\
\midrule
\endhead
\multicolumn{6}{r}{Continued on next page}\\
\endfoot
\bottomrule
\endlastfoot
Default & HM & 0.2165 $\pm$ 0.0174 & 0.1385 $\pm$ 0.0152 & 0.1537 $\pm$ 0.0229 & 0.1661 $\pm$ 0.0182\\*
 & LT & 0.3605 $\pm$ 0.0142 & 0.1068 $\pm$ 0.0581 & 0.1458 $\pm$ 0.0443 & 0.1580 $\pm$ 0.0207\\*
 & GraphSAGE & 0.3054 $\pm$ 0.0266 & 0.2097 $\pm$ 0.0460 & 0.2046 $\pm$ 0.0230 & 0.2340 $\pm$ 0.0407\\*
 & TGN & 0.2232 $\pm$ 0.0162 & 0.2387 $\pm$ 0.0590 & 0.2113 $\pm$ 0.0354 & 0.2422 $\pm$ 0.0362\\*
 & PA & 0.4338 $\pm$ 0.0331 & 0.2561 $\pm$ 0.0592 & 0.2428 $\pm$ 0.0665 & 0.2618 $\pm$ 0.0481\\*
 & PR & 0.6702 $\pm$ 0.0450 & 0.1697 $\pm$ 0.0480 & 0.1850 $\pm$ 0.0408 & 0.1667 $\pm$ 0.0283\\*
 & LR & 0.3821 $\pm$ 0.0271 & 0.1516 $\pm$ 0.0715 & 0.1785 $\pm$ 0.0477 & 0.2097 $\pm$ 0.0408\\*
 & ACIR (Ours) & \textbf{0.2028} $\pm$ 0.0054 & \textbf{0.2792} $\pm$ 0.0728 & \textbf{0.2537} $\pm$ 0.0677 & \textbf{0.2708} $\pm$ 0.0495\\
\midrule
$L=3$ & HM & 0.2461 $\pm$ 0.0171 & 0.1293 $\pm$ 0.0233 & 0.1426 $\pm$ 0.0231 & 0.1558 $\pm$ 0.0207\\*
 & LT & 0.5646 $\pm$ 0.0383 & 0.0796 $\pm$ 0.0479 & 0.1040 $\pm$ 0.0418 & 0.1318 $\pm$ 0.0474\\*
 & GraphSAGE & 0.3165 $\pm$ 0.0210 & 0.3113 $\pm$ 0.0603 & 0.3323 $\pm$ 0.0459 & 0.3377 $\pm$ 0.0502\\*
 & TGN & 0.4034 $\pm$ 0.0534 & 0.4360 $\pm$ 0.0984 & 0.4094 $\pm$ 0.0856 & 0.4018 $\pm$ 0.0894\\*
 & PA & 0.3737 $\pm$ 0.0353 & 0.4458 $\pm$ 0.1296 & 0.4254 $\pm$ 0.1188 & 0.4139 $\pm$ 0.1092\\*
 & PR & 0.5846 $\pm$ 0.0425 & 0.2905 $\pm$ 0.0634 & 0.2768 $\pm$ 0.0530 & 0.2833 $\pm$ 0.0601\\*
 & LR & 0.3821 $\pm$ 0.0271 & 0.0882 $\pm$ 0.0466 & 0.1111 $\pm$ 0.0459 & 0.1351 $\pm$ 0.0401\\*
 & ACIR (Ours) & \textbf{0.2001} $\pm$ 0.0067 & \textbf{0.4770} $\pm$ 0.1436 & \textbf{0.4716} $\pm$ 0.1232 & \textbf{0.4451} $\pm$ 0.1074\\
\midrule
$L=12$ & HM & 0.2314 $\pm$ 0.0247 & 0.1477 $\pm$ 0.0212 & 0.1667 $\pm$ 0.0213 & 0.1831 $\pm$ 0.0232\\*
 & LT & 0.2746 $\pm$ 0.0085 & 0.1014 $\pm$ 0.0496 & 0.1569 $\pm$ 0.0268 & 0.2114 $\pm$ 0.0391\\*
 & GraphSAGE & 0.3162 $\pm$ 0.0163 & 0.1849 $\pm$ 0.0414 & 0.2117 $\pm$ 0.0358 & 0.2130 $\pm$ 0.0321\\*
 & TGN & 0.3219 $\pm$ 0.0392 & 0.1062 $\pm$ 0.0201 & 0.0941 $\pm$ 0.0183 & 0.0913 $\pm$ 0.0155\\*
 & PA & 0.4772 $\pm$ 0.0346 & 0.1461 $\pm$ 0.0404 & 0.1776 $\pm$ 0.0275 & 0.2021 $\pm$ 0.0259\\*
 & PR & 0.7312 $\pm$ 0.0584 & 0.1181 $\pm$ 0.0313 & 0.1146 $\pm$ 0.0235 & 0.1448 $\pm$ 0.0235\\*
 & LR & 0.3821 $\pm$ 0.0271 & \textbf{0.2510} $\pm$ 0.0689 & \textbf{0.2500} $\pm$ 0.0356 & 0.2696 $\pm$ 0.0508\\*
 & ACIR (Ours) & \textbf{0.2042} $\pm$ 0.0057 & 0.2075 $\pm$ 0.0473 & 0.2430 $\pm$ 0.0263 & \textbf{0.2711} $\pm$ 0.0158\\
\midrule
$H=1$ & HM & 0.0953 $\pm$ 0.0223 & 0.0839 $\pm$ 0.0489 & 0.1032 $\pm$ 0.0213 & 0.1195 $\pm$ 0.0277\\*
 & LT & 0.1329 $\pm$ 0.0192 & 0.1291 $\pm$ 0.0487 & 0.1484 $\pm$ 0.0354 & 0.1755 $\pm$ 0.0299\\*
 & GraphSAGE & 0.1346 $\pm$ 0.0343 & 0.1360 $\pm$ 0.0468 & 0.1424 $\pm$ 0.0475 & 0.1504 $\pm$ 0.0266\\*
 & TGN & 0.1362 $\pm$ 0.0454 & 0.1050 $\pm$ 0.0590 & 0.0988 $\pm$ 0.0421 & 0.1121 $\pm$ 0.0371\\*
 & PA & 0.1365 $\pm$ 0.0094 & 0.2207 $\pm$ 0.1000 & 0.2169 $\pm$ 0.0847 & 0.2313 $\pm$ 0.0859\\*
 & PR & 0.1849 $\pm$ 0.0227 & 0.1791 $\pm$ 0.0965 & 0.1661 $\pm$ 0.0762 & 0.1724 $\pm$ 0.0655\\*
 & LR & 0.1404 $\pm$ 0.0186 & 0.1443 $\pm$ 0.0364 & 0.1570 $\pm$ 0.0457 & 0.1839 $\pm$ 0.0628\\*
 & ACIR (Ours) & \textbf{0.0932} $\pm$ 0.0162 & \textbf{0.2360} $\pm$ 0.1165 & \textbf{0.2262} $\pm$ 0.1042 & \textbf{0.2460} $\pm$ 0.0935\\
\midrule
$H=6$ & HM & 0.4451 $\pm$ 0.0266 & 0.2199 $\pm$ 0.0345 & 0.2277 $\pm$ 0.0227 & 0.2243 $\pm$ 0.0152\\*
 & LT & 0.7539 $\pm$ 0.0254 & 0.1169 $\pm$ 0.0136 & 0.1695 $\pm$ 0.0244 & 0.1956 $\pm$ 0.0347\\*
 & GraphSAGE & 0.6899 $\pm$ 0.0178 & 0.2812 $\pm$ 0.0349 & \textbf{0.3453} $\pm$ 0.0301 & \textbf{0.3264} $\pm$ 0.0427\\*
 & TGN & 0.4915 $\pm$ 0.0227 & 0.2893 $\pm$ 0.0605 & 0.2768 $\pm$ 0.0305 & 0.3172 $\pm$ 0.0094\\*
 & PA & 1.1356 $\pm$ 0.0288 & 0.2651 $\pm$ 0.0776 & 0.2767 $\pm$ 0.0313 & 0.2867 $\pm$ 0.0389\\*
 & PR & 1.7272 $\pm$ 0.0123 & 0.2154 $\pm$ 0.0318 & 0.1854 $\pm$ 0.0242 & 0.2265 $\pm$ 0.0166\\*
 & LR & 0.7676 $\pm$ 0.0316 & 0.1896 $\pm$ 0.0418 & 0.2292 $\pm$ 0.0376 & 0.2358 $\pm$ 0.0310\\*
 & ACIR (Ours) & \textbf{0.3700} $\pm$ 0.0064 & \textbf{0.3139} $\pm$ 0.0841 & 0.2968 $\pm$ 0.0587 & 0.2844 $\pm$ 0.0629\\
\midrule
$\gamma=0$ & HM & 0.2248 $\pm$ 0.0102 & 0.1091 $\pm$ 0.0366 & 0.1245 $\pm$ 0.0336 & 0.1305 $\pm$ 0.0237\\*
 & LT & 0.3909 $\pm$ 0.0147 & 0.0865 $\pm$ 0.0503 & 0.1031 $\pm$ 0.0456 & 0.1173 $\pm$ 0.0222\\*
 & GraphSAGE & 0.2646 $\pm$ 0.0087 & 0.1148 $\pm$ 0.0424 & 0.1309 $\pm$ 0.0423 & 0.1855 $\pm$ 0.0407\\*
 & TGN & 0.2226 $\pm$ 0.0090 & 0.1960 $\pm$ 0.0608 & 0.1964 $\pm$ 0.0439 & 0.1999 $\pm$ 0.0565\\*
 & PA & 0.3746 $\pm$ 0.0257 & \textbf{0.2251} $\pm$ 0.0622 & \textbf{0.2091} $\pm$ 0.0389 & \textbf{0.2149} $\pm$ 0.0456\\*
 & PR & 0.4481 $\pm$ 0.0219 & 0.1392 $\pm$ 0.0313 & 0.1457 $\pm$ 0.0328 & 0.1601 $\pm$ 0.0293\\*
 & LR & 0.3922 $\pm$ 0.0126 & 0.1231 $\pm$ 0.0397 & 0.1339 $\pm$ 0.0532 & 0.1617 $\pm$ 0.0462\\*
 & ACIR (Ours) & \textbf{0.2199} $\pm$ 0.0080 & 0.2172 $\pm$ 0.0563 & 0.2002 $\pm$ 0.0414 & 0.1967 $\pm$ 0.0471\\
\midrule
$\gamma=0.25$ & HM & 0.2015 $\pm$ 0.0114 & 0.1234 $\pm$ 0.0266 & 0.1396 $\pm$ 0.0289 & 0.1484 $\pm$ 0.0190\\*
 & LT & 0.3626 $\pm$ 0.0131 & 0.0963 $\pm$ 0.0548 & 0.1271 $\pm$ 0.0467 & 0.1385 $\pm$ 0.0218\\*
 & GraphSAGE & 0.2607 $\pm$ 0.0125 & 0.1465 $\pm$ 0.0330 & 0.1952 $\pm$ 0.0226 & 0.2029 $\pm$ 0.0309\\*
 & TGN & 0.2005 $\pm$ 0.0086 & 0.2067 $\pm$ 0.0438 & 0.1921 $\pm$ 0.0517 & 0.2214 $\pm$ 0.0230\\*
 & PA & 0.3550 $\pm$ 0.0285 & 0.2366 $\pm$ 0.0390 & \textbf{0.2259} $\pm$ 0.0617 & \textbf{0.2313} $\pm$ 0.0490\\*
 & PR & 0.5070 $\pm$ 0.0262 & 0.1550 $\pm$ 0.0457 & 0.1579 $\pm$ 0.0241 & 0.1556 $\pm$ 0.0313\\*
 & LR & 0.3585 $\pm$ 0.0195 & 0.1360 $\pm$ 0.0580 & 0.1580 $\pm$ 0.0538 & 0.1849 $\pm$ 0.0502\\*
 & ACIR (Ours) & \textbf{0.1963} $\pm$ 0.0072 & \textbf{0.2369} $\pm$ 0.0490 & 0.2122 $\pm$ 0.0456 & 0.2215 $\pm$ 0.0419\\
\midrule
$\gamma=0.75$ & HM & 0.2464 $\pm$ 0.0258 & 0.1516 $\pm$ 0.0092 & 0.1654 $\pm$ 0.0197 & 0.1795 $\pm$ 0.0197\\*
 & LT & 0.3737 $\pm$ 0.0177 & 0.1230 $\pm$ 0.0598 & 0.1609 $\pm$ 0.0458 & 0.1892 $\pm$ 0.0207\\*
 & GraphSAGE & 0.3726 $\pm$ 0.0454 & 0.2304 $\pm$ 0.0483 & 0.2325 $\pm$ 0.0347 & 0.2422 $\pm$ 0.0417\\*
 & TGN & 0.2716 $\pm$ 0.0325 & 0.2404 $\pm$ 0.0482 & 0.2212 $\pm$ 0.0386 & 0.2573 $\pm$ 0.0376\\*
 & PA & 0.5699 $\pm$ 0.0525 & 0.2824 $\pm$ 0.0616 & 0.2812 $\pm$ 0.0842 & 0.2777 $\pm$ 0.0517\\*
 & PR & 0.9021 $\pm$ 0.0859 & 0.2055 $\pm$ 0.0378 & 0.2019 $\pm$ 0.0413 & 0.1825 $\pm$ 0.0306\\*
 & LR & 0.4232 $\pm$ 0.0350 & 0.1745 $\pm$ 0.0729 & 0.1901 $\pm$ 0.0645 & 0.2289 $\pm$ 0.0422\\*
 & ACIR (Ours) & \textbf{0.2184} $\pm$ 0.0043 & \textbf{0.3244} $\pm$ 0.0779 & \textbf{0.3009} $\pm$ 0.0850 & \textbf{0.3152} $\pm$ 0.0558\\
\midrule
$\gamma=1$ & HM & 0.2858 $\pm$ 0.0354 & 0.1609 $\pm$ 0.0131 & 0.1720 $\pm$ 0.0183 & 0.1871 $\pm$ 0.0208\\*
 & LT & 0.3975 $\pm$ 0.0227 & 0.1353 $\pm$ 0.0596 & 0.1866 $\pm$ 0.0463 & 0.2243 $\pm$ 0.0236\\*
 & GraphSAGE & 0.4761 $\pm$ 0.0646 & 0.2443 $\pm$ 0.0408 & 0.2242 $\pm$ 0.0375 & 0.2080 $\pm$ 0.0418\\*
 & TGN & 0.3325 $\pm$ 0.0520 & 0.2452 $\pm$ 0.0478 & 0.2312 $\pm$ 0.0372 & 0.2675 $\pm$ 0.0420\\*
 & PA & 0.7592 $\pm$ 0.0901 & 0.2989 $\pm$ 0.0779 & 0.3028 $\pm$ 0.0737 & 0.2962 $\pm$ 0.0418\\*
 & PR & 1.1986 $\pm$ 0.1472 & 0.2206 $\pm$ 0.0375 & 0.2012 $\pm$ 0.0508 & 0.1928 $\pm$ 0.0268\\*
 & LR & 0.4756 $\pm$ 0.0439 & 0.1900 $\pm$ 0.0601 & 0.2066 $\pm$ 0.0730 & 0.2524 $\pm$ 0.0400\\*
 & ACIR (Ours) & \textbf{0.2396} $\pm$ 0.0067 & \textbf{0.3742} $\pm$ 0.0808 & \textbf{0.3451} $\pm$ 0.0843 & \textbf{0.3563} $\pm$ 0.0570\\
\end{longtable}

\begin{longtable}{@{}llrrrr@{}}
\caption{Complete results for Metamath.}\label{tab:all_metamath}\\
\toprule
Setting & Method & MSE $\downarrow$ & SCR@25$^+$ $\uparrow$ & SCR@50$^+$ $\uparrow$ & SCR@100$^+$ $\uparrow$\\
\midrule
\endfirsthead
\multicolumn{6}{@{}l@{}}{\emph{Table~\thetable{} continued, Metamath.}}\\
\toprule
Setting & Method & MSE $\downarrow$ & SCR@25$^+$ $\uparrow$ & SCR@50$^+$ $\uparrow$ & SCR@100$^+$ $\uparrow$\\
\midrule
\endhead
\multicolumn{6}{r}{Continued on next page}\\
\endfoot
\bottomrule
\endlastfoot
Default & HM & 0.3731 $\pm$ 0.1527 & 0.0308 $\pm$ 0.0387 & 0.0332 $\pm$ 0.0253 & 0.0359 $\pm$ 0.0203\\*
 & LT & 0.5342 $\pm$ 0.2493 & 0.0953 $\pm$ 0.0946 & 0.1119 $\pm$ 0.1124 & 0.1320 $\pm$ 0.1275\\*
 & GraphSAGE & 0.2951 $\pm$ 0.1510 & 0.1138 $\pm$ 0.0780 & 0.0996 $\pm$ 0.0700 & 0.1199 $\pm$ 0.0746\\*
 & TGN & \textbf{0.2230} $\pm$ 0.0998 & \textbf{0.2457} $\pm$ 0.2026 & \textbf{0.2392} $\pm$ 0.2153 & \textbf{0.2407} $\pm$ 0.2100\\*
 & PA & 0.3043 $\pm$ 0.1195 & 0.2023 $\pm$ 0.2176 & 0.2164 $\pm$ 0.2185 & 0.2134 $\pm$ 0.2023\\*
 & PR & 0.4047 $\pm$ 0.1720 & 0.1262 $\pm$ 0.1307 & 0.1191 $\pm$ 0.1126 & 0.1191 $\pm$ 0.1008\\*
 & LR & 0.4292 $\pm$ 0.2716 & 0.0906 $\pm$ 0.1196 & 0.1114 $\pm$ 0.1375 & 0.1205 $\pm$ 0.1294\\*
 & ACIR (Ours) & 0.2303 $\pm$ 0.1065 & 0.2389 $\pm$ 0.2420 & 0.2325 $\pm$ 0.2353 & 0.2162 $\pm$ 0.2043\\
\midrule
$L=3$ & HM & 0.4017 $\pm$ 0.1973 & 0.0337 $\pm$ 0.0393 & 0.0352 $\pm$ 0.0254 & 0.0364 $\pm$ 0.0207\\*
 & LT & 0.6032 $\pm$ 0.3033 & 0.0766 $\pm$ 0.1137 & 0.0850 $\pm$ 0.1063 & 0.0966 $\pm$ 0.1056\\*
 & GraphSAGE & 0.4204 $\pm$ 0.2303 & 0.1663 $\pm$ 0.1408 & 0.1892 $\pm$ 0.1411 & 0.2266 $\pm$ 0.1386\\*
 & TGN & 0.4357 $\pm$ 0.1856 & 0.3752 $\pm$ 0.2445 & 0.3512 $\pm$ 0.2128 & 0.3311 $\pm$ 0.2129\\*
 & PA & 0.3695 $\pm$ 0.1502 & 0.3589 $\pm$ 0.2695 & 0.3407 $\pm$ 0.2445 & 0.3312 $\pm$ 0.2275\\*
 & PR & 0.5046 $\pm$ 0.2301 & 0.1961 $\pm$ 0.1787 & 0.2158 $\pm$ 0.1830 & 0.2053 $\pm$ 0.1629\\*
 & LR & 0.4292 $\pm$ 0.2716 & 0.0772 $\pm$ 0.1207 & 0.0845 $\pm$ 0.1130 & 0.1028 $\pm$ 0.1076\\*
 & ACIR (Ours) & \textbf{0.2357} $\pm$ 0.0905 & \textbf{0.3904} $\pm$ 0.2638 & \textbf{0.3747} $\pm$ 0.2403 & \textbf{0.3500} $\pm$ 0.2279\\
\midrule
$L=12$ & HM & 0.4146 $\pm$ 0.1271 & 0.0276 $\pm$ 0.0377 & 0.0310 $\pm$ 0.0246 & 0.0339 $\pm$ 0.0205\\*
 & LT & 0.3932 $\pm$ 0.2016 & 0.0707 $\pm$ 0.0659 & 0.0690 $\pm$ 0.0635 & 0.0987 $\pm$ 0.0746\\*
 & GraphSAGE & 0.2847 $\pm$ 0.1368 & 0.0632 $\pm$ 0.0735 & 0.0745 $\pm$ 0.0727 & 0.0879 $\pm$ 0.0660\\*
 & TGN & \textbf{0.2437} $\pm$ 0.1438 & \textbf{0.1741} $\pm$ 0.2068 & 0.1612 $\pm$ 0.1976 & 0.1416 $\pm$ 0.1659\\*
 & PA & 0.2962 $\pm$ 0.1235 & 0.1597 $\pm$ 0.2078 & 0.1605 $\pm$ 0.2120 & 0.1455 $\pm$ 0.1841\\*
 & PR & 0.3911 $\pm$ 0.1757 & 0.1097 $\pm$ 0.1029 & 0.0922 $\pm$ 0.0825 & 0.0736 $\pm$ 0.0660\\*
 & LR & 0.4292 $\pm$ 0.2716 & 0.0960 $\pm$ 0.1254 & 0.1209 $\pm$ 0.1402 & 0.1422 $\pm$ 0.1423\\*
 & ACIR (Ours) & 0.2495 $\pm$ 0.1138 & 0.1666 $\pm$ 0.2263 & \textbf{0.1655} $\pm$ 0.2053 & \textbf{0.1590} $\pm$ 0.1813\\
\midrule
$H=1$ & HM & 0.1999 $\pm$ 0.1220 & 0.0198 $\pm$ 0.0328 & 0.0207 $\pm$ 0.0222 & 0.0246 $\pm$ 0.0205\\*
 & LT & 0.2499 $\pm$ 0.1439 & \textbf{0.1504} $\pm$ 0.1641 & \textbf{0.1733} $\pm$ 0.1730 & \textbf{0.1758} $\pm$ 0.1587\\*
 & GraphSAGE & 0.1591 $\pm$ 0.1482 & 0.0764 $\pm$ 0.0629 & 0.0682 $\pm$ 0.0568 & 0.0767 $\pm$ 0.0585\\*
 & TGN & \textbf{0.1372} $\pm$ 0.1311 & 0.1127 $\pm$ 0.1390 & 0.1143 $\pm$ 0.1456 & 0.1232 $\pm$ 0.1407\\*
 & PA & 0.1658 $\pm$ 0.1225 & 0.1419 $\pm$ 0.1634 & 0.1437 $\pm$ 0.1567 & 0.1508 $\pm$ 0.1447\\*
 & PR & 0.1835 $\pm$ 0.1580 & 0.0882 $\pm$ 0.1269 & 0.0833 $\pm$ 0.0999 & 0.0766 $\pm$ 0.0755\\*
 & LR & 0.2082 $\pm$ 0.1673 & 0.1277 $\pm$ 0.1947 & 0.1396 $\pm$ 0.1837 & 0.1545 $\pm$ 0.1763\\*
 & ACIR (Ours) & 0.1529 $\pm$ 0.1179 & 0.1306 $\pm$ 0.1673 & 0.1408 $\pm$ 0.1608 & 0.1220 $\pm$ 0.1288\\
\midrule
$H=6$ & HM & 0.5361 $\pm$ 0.1194 & 0.0472 $\pm$ 0.0392 & 0.0422 $\pm$ 0.0224 & 0.0447 $\pm$ 0.0206\\*
 & LT & 0.8244 $\pm$ 0.2970 & 0.0887 $\pm$ 0.0708 & 0.1105 $\pm$ 0.0865 & 0.1295 $\pm$ 0.1031\\*
 & GraphSAGE & 1.0505 $\pm$ 0.2713 & 0.1686 $\pm$ 0.1383 & 0.1581 $\pm$ 0.1137 & 0.1570 $\pm$ 0.0966\\*
 & TGN & 0.3416 $\pm$ 0.0862 & \textbf{0.3920} $\pm$ 0.2759 & \textbf{0.3831} $\pm$ 0.2655 & \textbf{0.3567} $\pm$ 0.2550\\*
 & PA & 0.4740 $\pm$ 0.0827 & 0.2943 $\pm$ 0.2528 & 0.3120 $\pm$ 0.2557 & 0.2949 $\pm$ 0.2181\\*
 & PR & 0.7145 $\pm$ 0.1309 & 0.1959 $\pm$ 0.0898 & 0.1795 $\pm$ 0.0945 & 0.1654 $\pm$ 0.0845\\*
 & LR & 0.6051 $\pm$ 0.2597 & 0.0775 $\pm$ 0.0778 & 0.0982 $\pm$ 0.0940 & 0.1144 $\pm$ 0.0939\\*
 & ACIR (Ours) & \textbf{0.3104} $\pm$ 0.0908 & 0.3470 $\pm$ 0.2603 & 0.3244 $\pm$ 0.2500 & 0.3006 $\pm$ 0.2328\\
\midrule
$\gamma=0$ & HM & 0.2144 $\pm$ 0.0793 & 0.0207 $\pm$ 0.0239 & 0.0222 $\pm$ 0.0164 & 0.0266 $\pm$ 0.0125\\*
 & LT & 0.2866 $\pm$ 0.1302 & 0.0670 $\pm$ 0.0534 & 0.0895 $\pm$ 0.0706 & 0.1052 $\pm$ 0.0725\\*
 & GraphSAGE & 0.1280 $\pm$ 0.0792 & 0.1291 $\pm$ 0.1146 & 0.1244 $\pm$ 0.1077 & 0.1282 $\pm$ 0.0997\\*
 & TGN & \textbf{0.1039} $\pm$ 0.0547 & 0.2524 $\pm$ 0.1987 & 0.2567 $\pm$ 0.1779 & 0.2652 $\pm$ 0.1685\\*
 & PA & 0.1135 $\pm$ 0.0623 & \textbf{0.3002} $\pm$ 0.2136 & \textbf{0.2865} $\pm$ 0.2182 & \textbf{0.2920} $\pm$ 0.1947\\*
 & PR & 0.1582 $\pm$ 0.0947 & 0.1677 $\pm$ 0.1099 & 0.1832 $\pm$ 0.1259 & 0.1819 $\pm$ 0.1244\\*
 & LR & 0.2461 $\pm$ 0.1336 & 0.0802 $\pm$ 0.0787 & 0.0957 $\pm$ 0.0894 & 0.1186 $\pm$ 0.0931\\*
 & ACIR (Ours) & 0.1234 $\pm$ 0.0536 & 0.2488 $\pm$ 0.2122 & 0.2404 $\pm$ 0.1981 & 0.2482 $\pm$ 0.1744\\
\midrule
$\gamma=0.25$ & HM & 0.2725 $\pm$ 0.1114 & 0.0266 $\pm$ 0.0322 & 0.0275 $\pm$ 0.0204 & 0.0317 $\pm$ 0.0169\\*
 & LT & 0.3866 $\pm$ 0.1817 & 0.0826 $\pm$ 0.0766 & 0.0991 $\pm$ 0.0901 & 0.1117 $\pm$ 0.0950\\*
 & GraphSAGE & 0.1821 $\pm$ 0.1084 & 0.1020 $\pm$ 0.0859 & 0.0978 $\pm$ 0.0842 & 0.1097 $\pm$ 0.0671\\*
 & TGN & \textbf{0.1442} $\pm$ 0.0725 & \textbf{0.2326} $\pm$ 0.1951 & \textbf{0.2306} $\pm$ 0.1961 & 0.2461 $\pm$ 0.2007\\*
 & PA & 0.1758 $\pm$ 0.0916 & 0.2262 $\pm$ 0.2095 & 0.2265 $\pm$ 0.2261 & \textbf{0.2461} $\pm$ 0.2087\\*
 & PR & 0.2307 $\pm$ 0.1358 & 0.1379 $\pm$ 0.1387 & 0.1382 $\pm$ 0.1361 & 0.1405 $\pm$ 0.1281\\*
 & LR & 0.3110 $\pm$ 0.1915 & 0.0856 $\pm$ 0.1052 & 0.0980 $\pm$ 0.1182 & 0.1110 $\pm$ 0.1104\\*
 & ACIR (Ours) & 0.1621 $\pm$ 0.0744 & 0.2274 $\pm$ 0.2339 & 0.2284 $\pm$ 0.2162 & 0.2352 $\pm$ 0.2041\\
\midrule
$\gamma=0.75$ & HM & 0.5502 $\pm$ 0.2133 & 0.0352 $\pm$ 0.0449 & 0.0396 $\pm$ 0.0311 & 0.0399 $\pm$ 0.0236\\*
 & LT & 0.7741 $\pm$ 0.3540 & 0.1205 $\pm$ 0.1505 & 0.1323 $\pm$ 0.1484 & 0.1655 $\pm$ 0.1885\\*
 & GraphSAGE & 0.5347 $\pm$ 0.2263 & 0.1120 $\pm$ 0.0841 & 0.1126 $\pm$ 0.0850 & 0.1308 $\pm$ 0.0856\\*
 & TGN & 0.3553 $\pm$ 0.1556 & \textbf{0.2543} $\pm$ 0.2251 & \textbf{0.2578} $\pm$ 0.2276 & \textbf{0.2343} $\pm$ 0.2196\\*
 & PA & 0.5691 $\pm$ 0.1531 & 0.1997 $\pm$ 0.2148 & 0.2044 $\pm$ 0.2096 & 0.1948 $\pm$ 0.1888\\*
 & PR & 0.8054 $\pm$ 0.2184 & 0.1104 $\pm$ 0.0984 & 0.1127 $\pm$ 0.0913 & 0.1101 $\pm$ 0.0783\\*
 & LR & 0.6295 $\pm$ 0.4034 & 0.1103 $\pm$ 0.1411 & 0.1193 $\pm$ 0.1467 & 0.1336 $\pm$ 0.1639\\*
 & ACIR (Ours) & \textbf{0.3523} $\pm$ 0.1515 & 0.2394 $\pm$ 0.2269 & 0.2188 $\pm$ 0.2001 & 0.2080 $\pm$ 0.1855\\
\midrule
$\gamma=1$ & HM & 0.9297 $\pm$ 0.3498 & 0.0383 $\pm$ 0.0490 & 0.0438 $\pm$ 0.0351 & 0.0420 $\pm$ 0.0266\\*
 & LT & 1.2210 $\pm$ 0.5509 & 0.1500 $\pm$ 0.1955 & 0.1750 $\pm$ 0.2295 & 0.1956 $\pm$ 0.2586\\*
 & GraphSAGE & 0.9628 $\pm$ 0.3307 & 0.1307 $\pm$ 0.1132 & 0.1354 $\pm$ 0.1042 & 0.1432 $\pm$ 0.0961\\*
 & TGN & 0.6274 $\pm$ 0.2696 & \textbf{0.2721} $\pm$ 0.2297 & \textbf{0.2600} $\pm$ 0.2423 & \textbf{0.2391} $\pm$ 0.2319\\*
 & PA & 1.1904 $\pm$ 0.2196 & 0.2037 $\pm$ 0.2150 & 0.2035 $\pm$ 0.1982 & 0.1897 $\pm$ 0.1800\\*
 & PR & 1.8012 $\pm$ 0.3495 & 0.1184 $\pm$ 0.0889 & 0.1147 $\pm$ 0.0858 & 0.1110 $\pm$ 0.0750\\*
 & LR & 1.0088 $\pm$ 0.6394 & 0.1246 $\pm$ 0.1678 & 0.1379 $\pm$ 0.1908 & 0.1518 $\pm$ 0.2119\\*
 & ACIR (Ours) & \textbf{0.6071} $\pm$ 0.2363 & 0.1964 $\pm$ 0.1907 & 0.1815 $\pm$ 0.1804 & 0.1947 $\pm$ 0.1762\\
\end{longtable}

\begin{longtable}{@{}llrrrr@{}}
\caption{Complete results for Gene Ontology.}\label{tab:all_gene_ontology}\\
\toprule
Setting & Method & MSE $\downarrow$ & SCR@25$^+$ $\uparrow$ & SCR@50$^+$ $\uparrow$ & SCR@100$^+$ $\uparrow$\\
\midrule
\endfirsthead
\multicolumn{6}{@{}l@{}}{\emph{Table~\thetable{} continued, Gene Ontology.}}\\
\toprule
Setting & Method & MSE $\downarrow$ & SCR@25$^+$ $\uparrow$ & SCR@50$^+$ $\uparrow$ & SCR@100$^+$ $\uparrow$\\
\midrule
\endhead
\multicolumn{6}{r}{Continued on next page}\\
\endfoot
\bottomrule
\endlastfoot
Default & HM & 0.0091 $\pm$ 0.0023 & 0.0013 $\pm$ 0.0055 & 0.0039 $\pm$ 0.0062 & 0.0043 $\pm$ 0.0053\\*
 & LT & 0.0120 $\pm$ 0.0029 & 0.0210 $\pm$ 0.0279 & 0.0321 $\pm$ 0.0279 & 0.0460 $\pm$ 0.0249\\*
 & GraphSAGE & 0.0072 $\pm$ 0.0024 & 0.0428 $\pm$ 0.0426 & 0.0498 $\pm$ 0.0336 & 0.0609 $\pm$ 0.0350\\*
 & TGN & 0.0109 $\pm$ 0.0022 & 0.1212 $\pm$ 0.0402 & 0.1365 $\pm$ 0.0401 & 0.1355 $\pm$ 0.0350\\*
 & PA & 0.0057 $\pm$ 0.0024 & 0.1186 $\pm$ 0.0568 & 0.1096 $\pm$ 0.0446 & 0.1051 $\pm$ 0.0365\\*
 & PR & 0.0053 $\pm$ 0.0018 & \textbf{0.1590} $\pm$ 0.0679 & \textbf{0.1498} $\pm$ 0.0555 & \textbf{0.1514} $\pm$ 0.0524\\*
 & LR & 0.0103 $\pm$ 0.0038 & 0.0223 $\pm$ 0.0298 & 0.0309 $\pm$ 0.0302 & 0.0534 $\pm$ 0.0297\\*
 & ACIR (Ours) & \textbf{0.0050} $\pm$ 0.0013 & 0.1309 $\pm$ 0.0553 & 0.1250 $\pm$ 0.0551 & 0.1269 $\pm$ 0.0438\\
\midrule
$L=3$ & HM & 0.0090 $\pm$ 0.0020 & 0.0012 $\pm$ 0.0051 & 0.0037 $\pm$ 0.0057 & 0.0046 $\pm$ 0.0059\\*
 & LT & 0.0156 $\pm$ 0.0061 & 0.0098 $\pm$ 0.0182 & 0.0175 $\pm$ 0.0203 & 0.0425 $\pm$ 0.0390\\*
 & GraphSAGE & 0.0070 $\pm$ 0.0025 & 0.1349 $\pm$ 0.0856 & 0.1305 $\pm$ 0.0676 & 0.1314 $\pm$ 0.0539\\*
 & TGN & 0.0073 $\pm$ 0.0026 & 0.2147 $\pm$ 0.0952 & 0.2040 $\pm$ 0.0603 & 0.2063 $\pm$ 0.0538\\*
 & PA & 0.0057 $\pm$ 0.0023 & 0.1692 $\pm$ 0.0876 & 0.1679 $\pm$ 0.0650 & 0.1546 $\pm$ 0.0471\\*
 & PR & \textbf{0.0052} $\pm$ 0.0017 & \textbf{0.2273} $\pm$ 0.0830 & \textbf{0.2237} $\pm$ 0.0692 & \textbf{0.2154} $\pm$ 0.0611\\*
 & LR & 0.0103 $\pm$ 0.0038 & 0.0114 $\pm$ 0.0212 & 0.0211 $\pm$ 0.0277 & 0.0406 $\pm$ 0.0351\\*
 & ACIR (Ours) & 0.0053 $\pm$ 0.0014 & 0.1962 $\pm$ 0.0885 & 0.2071 $\pm$ 0.0843 & 0.2122 $\pm$ 0.0659\\
\midrule
$L=12$ & HM & 0.0103 $\pm$ 0.0028 & 0.0010 $\pm$ 0.0042 & 0.0030 $\pm$ 0.0053 & 0.0037 $\pm$ 0.0048\\*
 & LT & 0.0098 $\pm$ 0.0021 & 0.0477 $\pm$ 0.0452 & 0.0595 $\pm$ 0.0426 & 0.0573 $\pm$ 0.0378\\*
 & GraphSAGE & 0.0067 $\pm$ 0.0029 & 0.0123 $\pm$ 0.0177 & 0.0104 $\pm$ 0.0134 & 0.0070 $\pm$ 0.0094\\*
 & TGN & 0.0067 $\pm$ 0.0028 & 0.0695 $\pm$ 0.0454 & 0.0665 $\pm$ 0.0369 & 0.0676 $\pm$ 0.0271\\*
 & PA & 0.0059 $\pm$ 0.0023 & 0.0736 $\pm$ 0.0537 & 0.0635 $\pm$ 0.0395 & 0.0719 $\pm$ 0.0318\\*
 & PR & 0.0056 $\pm$ 0.0019 & \textbf{0.0886} $\pm$ 0.0428 & \textbf{0.0924} $\pm$ 0.0477 & \textbf{0.0997} $\pm$ 0.0427\\*
 & LR & 0.0103 $\pm$ 0.0038 & 0.0367 $\pm$ 0.0422 & 0.0473 $\pm$ 0.0395 & 0.0620 $\pm$ 0.0352\\*
 & ACIR (Ours) & \textbf{0.0054} $\pm$ 0.0012 & 0.0693 $\pm$ 0.0455 & 0.0642 $\pm$ 0.0365 & 0.0743 $\pm$ 0.0317\\
\midrule
$H=1$ & HM & 0.0027 $\pm$ 0.0011 & 0.0001 $\pm$ 0.0004 & 0.0007 $\pm$ 0.0029 & 0.0009 $\pm$ 0.0021\\*
 & LT & 0.0032 $\pm$ 0.0012 & 0.0381 $\pm$ 0.0563 & 0.0372 $\pm$ 0.0385 & 0.0588 $\pm$ 0.0326\\*
 & GraphSAGE & 0.0023 $\pm$ 0.0016 & 0.0081 $\pm$ 0.0229 & 0.0079 $\pm$ 0.0220 & 0.0068 $\pm$ 0.0215\\*
 & TGN & 0.0049 $\pm$ 0.0014 & 0.0496 $\pm$ 0.0394 & 0.0574 $\pm$ 0.0361 & 0.0646 $\pm$ 0.0371\\*
 & PA & 0.0020 $\pm$ 0.0014 & 0.0591 $\pm$ 0.0536 & 0.0565 $\pm$ 0.0423 & 0.0614 $\pm$ 0.0375\\*
 & PR & 0.0020 $\pm$ 0.0012 & \textbf{0.1063} $\pm$ 0.0719 & \textbf{0.1026} $\pm$ 0.0604 & \textbf{0.1136} $\pm$ 0.0527\\*
 & LR & 0.0033 $\pm$ 0.0015 & 0.0221 $\pm$ 0.0272 & 0.0377 $\pm$ 0.0421 & 0.0649 $\pm$ 0.0414\\*
 & ACIR (Ours) & \textbf{0.0018} $\pm$ 0.0010 & 0.0713 $\pm$ 0.0621 & 0.0676 $\pm$ 0.0473 & 0.0791 $\pm$ 0.0409\\
\midrule
$H=6$ & HM & 0.0192 $\pm$ 0.0044 & 0.0019 $\pm$ 0.0054 & 0.0055 $\pm$ 0.0081 & 0.0063 $\pm$ 0.0046\\*
 & LT & 0.0272 $\pm$ 0.0054 & 0.0177 $\pm$ 0.0274 & 0.0304 $\pm$ 0.0268 & 0.0392 $\pm$ 0.0157\\*
 & GraphSAGE & 0.0141 $\pm$ 0.0020 & 0.0840 $\pm$ 0.0523 & 0.0935 $\pm$ 0.0425 & 0.1213 $\pm$ 0.0406\\*
 & TGN & 0.0171 $\pm$ 0.0025 & \textbf{0.2127} $\pm$ 0.0443 & \textbf{0.2205} $\pm$ 0.0467 & \textbf{0.2126} $\pm$ 0.0358\\*
 & PA & 0.0110 $\pm$ 0.0028 & 0.1877 $\pm$ 0.0494 & 0.1577 $\pm$ 0.0334 & 0.1581 $\pm$ 0.0275\\*
 & PR & 0.0096 $\pm$ 0.0022 & 0.1966 $\pm$ 0.0547 & 0.1894 $\pm$ 0.0553 & 0.1964 $\pm$ 0.0493\\*
 & LR & 0.0195 $\pm$ 0.0060 & 0.0210 $\pm$ 0.0284 & 0.0339 $\pm$ 0.0307 & 0.0477 $\pm$ 0.0313\\*
 & ACIR (Ours) & \textbf{0.0094} $\pm$ 0.0012 & 0.1930 $\pm$ 0.0822 & 0.1887 $\pm$ 0.0639 & 0.1885 $\pm$ 0.0507\\
\midrule
$\gamma=0$ & HM & 0.0060 $\pm$ 0.0017 & 0.0014 $\pm$ 0.0058 & 0.0045 $\pm$ 0.0072 & 0.0046 $\pm$ 0.0062\\*
 & LT & 0.0072 $\pm$ 0.0020 & 0.0252 $\pm$ 0.0262 & 0.0253 $\pm$ 0.0219 & 0.0304 $\pm$ 0.0160\\*
 & GraphSAGE & 0.0028 $\pm$ 0.0012 & 0.0223 $\pm$ 0.0211 & 0.0162 $\pm$ 0.0147 & 0.0099 $\pm$ 0.0095\\*
 & TGN & 0.0057 $\pm$ 0.0010 & \textbf{0.1017} $\pm$ 0.0598 & \textbf{0.1005} $\pm$ 0.0433 & \textbf{0.1037} $\pm$ 0.0265\\*
 & PA & \textbf{0.0025} $\pm$ 0.0011 & 0.0756 $\pm$ 0.0486 & 0.0931 $\pm$ 0.0411 & 0.0787 $\pm$ 0.0316\\*
 & PR & 0.0036 $\pm$ 0.0016 & 0.0655 $\pm$ 0.0445 & 0.0682 $\pm$ 0.0267 & 0.0659 $\pm$ 0.0229\\*
 & LR & 0.0060 $\pm$ 0.0024 & 0.0254 $\pm$ 0.0274 & 0.0246 $\pm$ 0.0221 & 0.0213 $\pm$ 0.0163\\*
 & ACIR (Ours) & 0.0025 $\pm$ 0.0009 & 0.0744 $\pm$ 0.0545 & 0.0938 $\pm$ 0.0376 & 0.0763 $\pm$ 0.0291\\
\midrule
$\gamma=0.25$ & HM & 0.0070 $\pm$ 0.0019 & 0.0014 $\pm$ 0.0057 & 0.0046 $\pm$ 0.0066 & 0.0046 $\pm$ 0.0056\\*
 & LT & 0.0087 $\pm$ 0.0023 & 0.0181 $\pm$ 0.0228 & 0.0229 $\pm$ 0.0169 & 0.0327 $\pm$ 0.0195\\*
 & GraphSAGE & 0.0039 $\pm$ 0.0018 & 0.0137 $\pm$ 0.0177 & 0.0106 $\pm$ 0.0137 & 0.0082 $\pm$ 0.0113\\*
 & TGN & 0.0074 $\pm$ 0.0015 & 0.1043 $\pm$ 0.0564 & \textbf{0.1130} $\pm$ 0.0273 & \textbf{0.1115} $\pm$ 0.0278\\*
 & PA & 0.0034 $\pm$ 0.0015 & 0.0896 $\pm$ 0.0514 & 0.0883 $\pm$ 0.0461 & 0.0836 $\pm$ 0.0311\\*
 & PR & 0.0040 $\pm$ 0.0016 & \textbf{0.1136} $\pm$ 0.0501 & 0.1071 $\pm$ 0.0367 & 0.1009 $\pm$ 0.0324\\*
 & LR & 0.0074 $\pm$ 0.0029 & 0.0192 $\pm$ 0.0318 & 0.0258 $\pm$ 0.0220 & 0.0421 $\pm$ 0.0197\\*
 & ACIR (Ours) & \textbf{0.0033} $\pm$ 0.0011 & 0.0907 $\pm$ 0.0418 & 0.0947 $\pm$ 0.0365 & 0.0962 $\pm$ 0.0337\\
\midrule
$\gamma=0.75$ & HM & 0.0125 $\pm$ 0.0027 & 0.0012 $\pm$ 0.0049 & 0.0034 $\pm$ 0.0054 & 0.0040 $\pm$ 0.0047\\*
 & LT & 0.0174 $\pm$ 0.0037 & 0.0579 $\pm$ 0.0809 & 0.0495 $\pm$ 0.0464 & 0.0657 $\pm$ 0.0316\\*
 & GraphSAGE & 0.0108 $\pm$ 0.0026 & 0.0853 $\pm$ 0.0412 & 0.0886 $\pm$ 0.0555 & 0.0913 $\pm$ 0.0447\\*
 & TGN & 0.0159 $\pm$ 0.0034 & 0.1571 $\pm$ 0.0393 & 0.1712 $\pm$ 0.0507 & 0.1646 $\pm$ 0.0402\\*
 & PA & 0.0103 $\pm$ 0.0038 & 0.1489 $\pm$ 0.0572 & 0.1254 $\pm$ 0.0430 & 0.1230 $\pm$ 0.0408\\*
 & PR & 0.0078 $\pm$ 0.0025 & \textbf{0.1913} $\pm$ 0.0741 & \textbf{0.2003} $\pm$ 0.0746 & \textbf{0.1984} $\pm$ 0.0587\\*
 & LR & 0.0149 $\pm$ 0.0049 & 0.0354 $\pm$ 0.0458 & 0.0482 $\pm$ 0.0400 & 0.0652 $\pm$ 0.0450\\*
 & ACIR (Ours) & \textbf{0.0077} $\pm$ 0.0018 & 0.1728 $\pm$ 0.0928 & 0.1567 $\pm$ 0.0734 & 0.1659 $\pm$ 0.0674\\
\midrule
$\gamma=1$ & HM & 0.0181 $\pm$ 0.0034 & 0.0010 $\pm$ 0.0041 & 0.0029 $\pm$ 0.0047 & 0.0037 $\pm$ 0.0043\\*
 & LT & 0.0253 $\pm$ 0.0049 & 0.0635 $\pm$ 0.0691 & 0.0737 $\pm$ 0.0502 & 0.0776 $\pm$ 0.0403\\*
 & GraphSAGE & 0.0158 $\pm$ 0.0031 & 0.1116 $\pm$ 0.0434 & 0.1125 $\pm$ 0.0609 & 0.1134 $\pm$ 0.0454\\*
 & TGN & 0.0235 $\pm$ 0.0047 & 0.2158 $\pm$ 0.0718 & 0.1944 $\pm$ 0.0614 & 0.1901 $\pm$ 0.0456\\*
 & PA & 0.0185 $\pm$ 0.0061 & 0.1584 $\pm$ 0.0555 & 0.1324 $\pm$ 0.0372 & 0.1318 $\pm$ 0.0392\\*
 & PR & 0.0127 $\pm$ 0.0037 & 0.2255 $\pm$ 0.0752 & \textbf{0.2336} $\pm$ 0.0781 & \textbf{0.2203} $\pm$ 0.0637\\*
 & LR & 0.0220 $\pm$ 0.0062 & 0.0674 $\pm$ 0.0657 & 0.0676 $\pm$ 0.0510 & 0.0728 $\pm$ 0.0481\\*
 & ACIR (Ours) & \textbf{0.0120} $\pm$ 0.0026 & \textbf{0.2326} $\pm$ 0.1162 & 0.2118 $\pm$ 0.0951 & 0.2153 $\pm$ 0.0847\\
\end{longtable}

\endgroup

\subsection{Additional Analysis of Dataset-Specific Forecasting Patterns}
\label{app:failure_analysis}

These diagnostics examine the utilization patterns discussed in Section~\ref{sec:forecasting_performance}. They use the 17 default-setting test origins for each of Metamath and GO. The archived \href{https://github.com/gjtjwns06-ui/metamath-impact-pilot/tree/f8336abed34fb1b5e0f35d97db5ed58b26170959/results/monthly_ablation_60/diagnostics}{diagnostic records} contain the origin-level breakdowns.

\subsubsection{Discontinued Utilization in Metamath}

Consider theorems with recent utilization and zero future importance growth, \(\mathcal C_t=\{v\in V_t:B_t(v)>0,\ Y_t(v)=0\}\). Across test origins, the mean share of candidates in this group is about 14\%. ACIR often forecasts further use for these theorems. Table~\ref{tab:metamath_discontinued} separates the MSE averaged within this group from its contribution to total MSE, which divides by the full candidate count. The extra error from this group is partly offset by errors elsewhere.

The archived memory diagnostic refits TGN with its carried GRU memory zeroed before each monthly update. The resulting MSE rises from 0.2230 to 0.2432. The observed increase supports the relevance of retained interaction history for this comparison.

\begin{table}[!htbp]
    \centering
    \caption{Metamath diagnostics averaged over test origins. Group values refer to \(\mathcal C_t\).}
    \label{tab:metamath_discontinued}
    \small
    \begin{tabular}{@{}lrrr@{}}
        \toprule
        Method & Within-group MSE & Group contribution & Overall MSE\\
        \midrule
        TGN & \textbf{0.2375} & \textbf{0.0350} & \textbf{0.2230}\\
        TGN with monthly memory reset & -- & -- & 0.2432\\
        ACIR & 0.3329 & 0.0470 & 0.2303\\
        \bottomrule
    \end{tabular}
\end{table}

\subsubsection{Sparse Growth in Gene Ontology}

Let \(\mathcal U_t=\{v\in V_t:Y_t(v)>0\}\) be the set of GO terms with positive future growth. This group contains about 1.1\% of candidates on an average test origin. With surprise residual \(e_t(v)=\widehat S_t(v)-S_t(v)\), the MSE in \eqref{eq:surprise_mse} separates into contributions from growing and other terms,
\[
    \operatorname{MSE}_t=
    \frac{1}{|V_t|}\sum_{v\in\mathcal U_t} e_t(v)^2+
    \frac{1}{|V_t|}\sum_{v\notin\mathcal U_t} e_t(v)^2 .
\]
Both sums use the full candidate count. Relative to PageRank, ACIR reduces the growth group's contribution by about \(0.0009\) and increases the other group's contribution by about \(0.0006\).

\begin{table}[!htbp]
    \centering
    \caption{GO contributions to overall MSE, averaged over test origins. Differences use unrounded values. Positive differences favor ACIR.}
    \label{tab:go_mse_contributions}
    \small
    \begin{tabular}{@{}lrrr@{}}
        \toprule
        Group & ACIR & PageRank & PageRank minus ACIR\\
        \midrule
        Future growth & \textbf{0.0034} & 0.0044 & \(+0.0009\)\\
        No future growth & 0.0015 & \textbf{0.0009} & \(-0.0006\)\\
        Total & \textbf{0.0050} & 0.0053 & \(+0.0003\)\\
        \bottomrule
    \end{tabular}
\end{table}

\FloatBarrier

\subsubsection{Unexpected Growth after Inactivity}

In the true top 100 by surprise at each GO test origin, about 82 terms on average have no recent growth, meaning \(B_t(v)=0\). ACIR forecasts zero future growth for about 19 of these terms. These zero forecasts receive zero predicted surprise and contribute to missed upward discoveries.

The archived \href{https://github.com/gjtjwns06-ui/metamath-impact-pilot/blob/f8336abed34fb1b5e0f35d97db5ed58b26170959/results/monthly_ablation_60/diagnostics/check_gene_ranking.py}{tail-weight diagnostic} assigns weight five to the 100 highest actual surprise scores at each training origin and weight one to the remaining scores. It uses the evaluator's actual-score tie rule and normalizes weights within each origin. As shown in Table~\ref{tab:go_discovery_diagnostic}, the reweighted fit increases both SCR at 100 and MSE relative to the ACIR fit used in the main experiments.

\begin{table}[!htbp]
    \centering
    \caption{GO default-setting discovery and the tail-reweighting diagnostic. SCR is a ratio.}
    \label{tab:go_discovery_diagnostic}
    \small
    \begin{tabular}{@{}lrr@{}}
        \toprule
        Method & MSE \(\downarrow\) & SCR@100\({}^{+}\) \(\uparrow\)\\
        \midrule
        ACIR & \textbf{0.0050} & 0.1269\\
        PageRank & 0.0053 & \textbf{0.1514}\\
        ACIR with fivefold tail weighting & 0.0065 & 0.1412\\
        \bottomrule
    \end{tabular}
\end{table}

The archived Bonferroni-adjusted paired 95\% intervals for the default MSE differences favoring ACIR are \([-0.0292,\,0.0158]\) against TGN on Metamath and \([-0.0002,\,0.0010]\) against PageRank on GO. Both intervals include zero. The error breakdowns and rankings describe the archived test windows.

\end{document}